\documentclass[aps,prl,amsmath,nofootinbib,amssymb,twocolumn]{revtex4-1}

\usepackage{graphicx}
\usepackage{dcolumn}
\usepackage{footmisc}
\usepackage{slashed}
\usepackage{bm}
\usepackage{hyperref}
\usepackage{xcolor}
\usepackage{float}

\graphicspath{{prl/fig/}{fig/}}

\begin{document}
\setlength{\abovedisplayskip}{5pt}
\setlength{\belowdisplayskip}{5pt}
\setlength{\abovedisplayshortskip}{5pt}
\setlength{\belowdisplayshortskip}{5pt}

\title{Neutrino Scattering as a Probe of Atomic Electron Distributions}

\author{Shicheng Wang}

\author{Jiajie Zhang}

\author{Jiajun Liao}
\email{liaojiajun@mail.sysu.edu.cn}

\affiliation{School of Physics, Sun Yat-sen University, Guangzhou, 510275, China}


\begin{abstract}
We report the first determination of an atomic screening length from coherent elastic neutrino--nucleus scattering (CE$\nu$NS). We revisit the Lindhard theory of nuclear-recoil quenching in germanium by calculating electronic stopping from the screened field of the recoiling ion and the local dielectric response of neighboring atoms. Our numerical solution of the Lindhard cascade equation shows that, at fixed recoil energy, the ionization yield increases with the spatial extent of the target electron cloud. Assuming exponential screening, we extract the Ge screening length $\Lambda_t=0.145^{+0.010}_{-0.008}~\text{\AA}$ at $1\sigma$ from the ionization spectra measured by COHERENT Ge-Mini and CONUS+ runs 1 and 2. This result is close to the $1/e$ screening radius of $0.157~\text{\AA}$ obtained independently from Dirac--Hartree--Fock--Slater calculations.
\end{abstract}

\maketitle

\textbf{Introduction.} Low-energy nuclear recoils in germanium, observed in coherent elastic neutrino--nucleus scattering (CE$\nu$NS)~\cite{COHERENT:2024axu,Ackermann:2025obx}, are also a signature sought in direct searches for dark matter~\cite{CoGeNT:2012sne,CDEX:2018Ge,SuperCDMS:2018gro}. As the recoiling atom slows down, its kinetic energy $E_R$ is shared between electronic excitations and the motion of surrounding atoms. A nuclear recoil therefore produces less ionization, on average, than an electron recoil of the same energy. This suppression is characterized by the nuclear-recoil quenching factor (QF), defined as $Q(E_R)=E_{\rm ee}/E_R$, where the electron-equivalent energy $E_{\rm ee}$ is the energy of an electron recoil yielding the same mean ionization signal~\cite{Lindhard:1963,Barker:2012ek,Sarkis:2020soy}. For reactor antineutrinos and light dark matter, the steep rise of the recoil spectra toward low energies makes the predicted rates particularly sensitive to $Q(E_R)$. An accurate determination of the QF at low energies is therefore essential for extracting the CE$\nu$NS cross section~\cite{Colaresi:2022obx}, searching for new physics~\cite{Liao:2021yog}, and setting limits on dark matter--nucleon scattering~\cite{SuperCDMS:2013eoh}.

\begin{figure}[t]
    \centering
    \includegraphics[width=\linewidth]{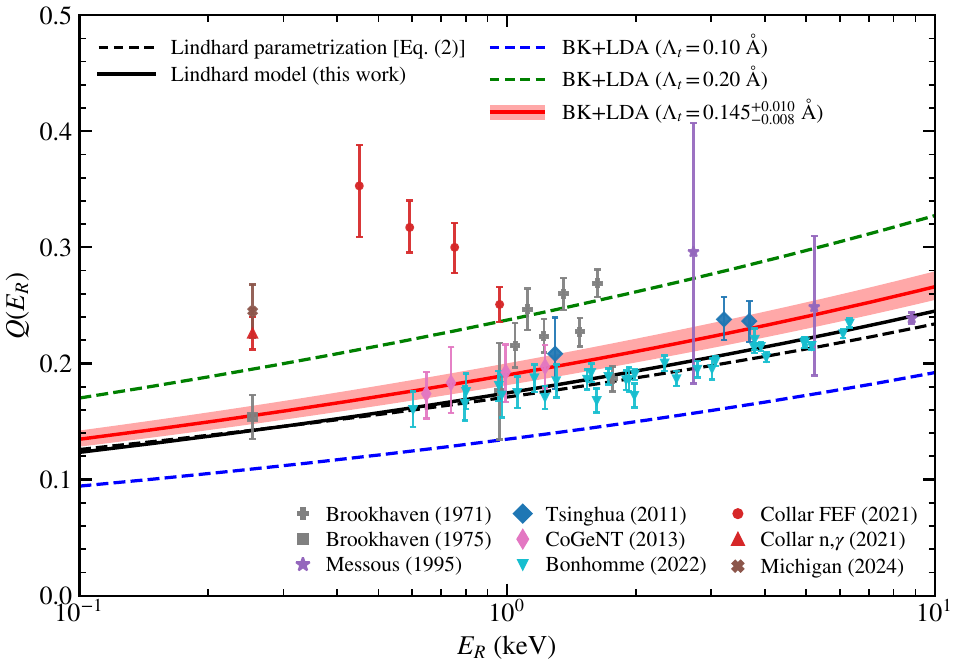}
    \caption{Ionization quenching factor $Q(E_R)$ in germanium as a function of recoil energy. The black curves compare the Lindhard parametrization in Eq.~\eqref{eq:lindhard_qf} (dashed) with the numerical solution of Eq.~\eqref{eq:lindhard_equation} (solid), both for $k=0.157$. The red curve and shaded band show the BK+LDA predictions for the best-fit value and $1\sigma$ interval of the target screening length $\Lambda_t$ inferred from the CE$\nu$NS spectra alone. The blue and green dashed curves correspond to $\Lambda_t=0.10$ and $0.20~\text{\AA}$, respectively. The data points show direct QF measurements~\cite{jones1971,jones1975,MESSOUS1995361,ruan2011gerda,CoGeNT:2012sne,Collar:2021fcl,Bonhomme:2022lcz,kavner2024,Kavner:2026ktt}.}
    \label{fig:qf}
\end{figure}

The Lindhard model~\cite{Lindhard:1963} is widely used to describe nuclear-recoil quenching. Direct QF measurements in germanium at recoil energies of several keV and above~\cite{Simon:2003SICANE,CoGeNT:2012sne,Bonhomme:2022lcz} are generally consistent with the conventional Lindhard prediction. However, at sub-keV recoil energies, substantial discrepancies have emerged among measurements and between some of the measured yields and the Lindhard prediction. Bonhomme et al.~\cite{Bonhomme:2022lcz} found the QF consistent with the Lindhard prediction down to $0.6$~keV, whereas Collar et al.~\cite{Collar:2021fcl} observed an upturn with decreasing recoil energy using iron-filtered neutrons. For 254-eV recoils produced by neutron capture on $^{72}$Ge, Jones and Kraner~\cite{jones1975} found agreement with the Lindhard model in 1975, whereas recent measurements from Collar et al.~\cite{Collar:2021fcl} and Kavner and Jovanovic~\cite{kavner2024} indicated enhanced ionization. More recently, Kavner et al.~\cite{Kavner:2026ktt} measured the energy of the accompanying $68.75$-keV $\gamma$ ray more precisely. With the updated $\gamma$-ray energy subtracted from the previously measured sum peaks, the yields inferred from the data of Collar et al. and Kavner and Jovanovic exceed the Lindhard prediction by $5.9\sigma$ and $4.5\sigma$, respectively. Note that in the Lindhard model, a Ge recoil of several keV initiates a collision cascade in which sub-keV secondary recoils also contribute to the total ionization. These discrepancies in neutron-based measurements motivate an independent determination of the QF from CE$\nu$NS. 

Since its first experimental observation by the COHERENT Collaboration in 2017~\cite{COHERENT:2017ipa}, CE$\nu$NS has been observed using a variety of nuclear targets~\cite{COHERENT:2020iec,COHERENT:2021xmm,PandaX:2024muv,XENON:2024ijk}. Both COHERENT~\cite{COHERENT:2024axu,COHERENT:2026yje} and CONUS+~\cite{Ackermann:2025obx,Ackermann:2026bup} have now observed CE$\nu$NS in germanium. Assuming the Standard Model (SM) CE$\nu$NS cross section, one can use the measured ionization-energy spectra to constrain the QF~\cite{Liao:2022hno,DeRomeri:2026dac}. Existing analyses generally adopt the conventional Lindhard parametrization, in which the dimensionless parameter $k$ is introduced to characterize the strength of velocity-proportional electronic stopping, with a theoretical value of $\sim 0.157$ for germanium~\cite{Lindhard1961,Lindhard:1963,Ziegler1988}. Treating $k$ as a free parameter, CONUS and TEXONO have obtained upper limits of $k<0.21$ and $k<0.205$ at the $90\%$ confidence level (CL), respectively~\cite{CONUSCollaboration:2024kvo,TEXONO:2026eyr}. Fitting the ionization spectra from CONUS+ Run~1~\cite{Ackermann:2025obx} and COHERENT Ge-Mini~\cite{COHERENT:2026yje} without an external constraint on the QF, De Romeri et al. obtained $k=0.167\pm0.018$ at the $1\sigma$ CL~\cite{DeRomeri:2026dac}.
Sorensen~\cite{Sorensen:2014sla} proposed a correction to the QF proportional to $1/E_R$, later applied to CE$\nu$NS~\cite{Liao:2021yog,Liao:2022hno}. Atzori Corona et al.~\cite{AtzoriCorona:2026wbu} constrained its coefficient jointly with $k$ using reactor and COHERENT Ge data. In both parametrizations, the Lindhard--Scharff (LS) stopping law approximate atomic-number scaling and an empirical correction factor~\cite{Lindhard1961}, and, as noted in Refs~\cite{Moneta1997,sigmund2014,Sigmund2008}, its original derivation was not published in detail. These fits constrain the ionization yield but do not relate it to the spatial distribution of the target electrons.

In this Letter, we relate nuclear-recoil quenching to atomic structure by calculating electronic stopping from the electron distributions of both the recoiling Ge ion and the target atom. In the Brandt--Kitagawa (BK) model~\cite{Brandt1982}, the electrons bound to the ion screen its nuclear charge, giving rise to a momentum-dependent effective charge. We evaluate the dielectric response to this screened field in the local-density approximation (LDA), using the electron density at each radius in the target atom. For an exponential screening function, the radial electron density is specified by a single length $\Lambda_t$. We solve the Lindhard equation numerically, retaining the energy dependence of the electronic stopping cross section throughout the recoil cascade. The solution gives the QF as a function of $E_R$ and $\Lambda_t$ without fitting the Lindhard parameter $k$. As illustrated in Fig.~\ref{fig:qf}, a larger $\Lambda_t$ leads to stronger electronic stopping and hence a larger QF. From a joint fit to the CE$\nu$NS ionization spectra measured by COHERENT Ge-Mini~\cite{COHERENT:2026yje} and CONUS+ runs 1 and 2~\cite{Ackermann:2025obx,Ackermann:2026bup}, we determine $\Lambda_t=0.145^{+0.010}_{-0.008}~\text{\AA}$ at $1\sigma$ without input from direct QF measurements. The screening length inferred from the neutrino spectra is consistent with the value of $0.157~\text{\AA}$ obtained from self-consistent Dirac--Hartree--Fock--Slater (DHFS) atomic calculations~\cite{Salvat:1987zz}. Neutrino scattering on nuclei thus provides an independent experimental test of atomic screening in germanium at subangstrom distances.

\textbf{Lindhard Model.} In the Lindhard framework~\cite{Lindhard:1963}, a recoiling atom dissipates its initial kinetic energy through a cascade of collisions with atoms and electrons in the detector material. Let $\bar{\nu}(E_R)$ denote the average energy left in atomic motion at the end of the cascade. The nuclear-recoil QF is given by $Q(E_R)=1-\bar{\nu}(E_R)/E_R$.
Following Lindhard et al.~\cite{Lindhard:1963}, we neglect the binding energy of the struck atom in the lattice and the transfer of energy from secondary electrons back to atomic motion. Since appreciable nuclear energy transfers require closer encounters than most electronic excitations, we neglect correlations between the two processes and obtain the integro-differential equation~\cite{Lindhard:1963}
\begin{equation}
    S_e(E_R)\bar{\nu}'(E_R)=\int d\sigma_n\left[\bar{\nu}(E_R-T_n)-\bar{\nu}(E_R)+\bar{\nu}(T_n)\right]\,,
    \label{eq:lindhard_equation}
\end{equation}
where $S_e(E_R)$ is the electronic stopping cross section per target atom, $d\sigma_n$ is the nuclear differential scattering cross section, and $T_n$ is the energy transferred to the struck atom. We use the parametrization of Winterbon et al.~\cite{Winterbon1970} for nuclear scattering in the Thomas--Fermi (TF) potential~\cite{Lindhard:1963,Lindhard1968} and keep $d\sigma_n$ fixed when varying the target electron distribution in $S_e$; see Sec.~A.1 of the Supplemental Material for more details.

\begin{figure}[t]
    \centering
    \includegraphics[width=\linewidth]{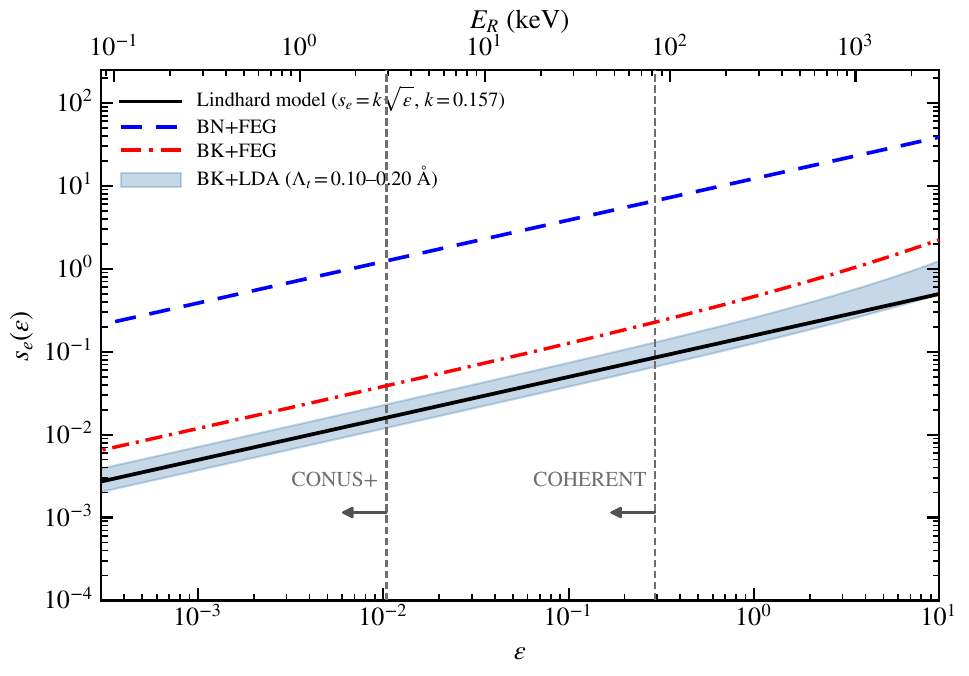}
    \caption{Reduced electronic stopping power $s_e(\epsilon)$ for germanium recoils. The solid black curve represents the LS prediction with $k=0.157$. The blue dashed curve represents the results obtained from dielectric response theory for a bare nucleus (BN+FEG). The red dash-dotted curve includes the bound electrons of the projectile (BK+FEG). The blue band shows the additional effect of the nonuniform target density (BK+LDA) for $\Lambda_t=0.10$--$0.20~\text{\AA}$. Vertical lines mark approximate recoil endpoints for reactor and stopped-pion neutrinos. }
    \label{fig:Se}
\end{figure}

For electronic stopping, the LS expression for $S_e(E_R)$ is given in Eq.~\eqref{eq:supp_ls_stopping} of the Supplemental Material~\cite{Lindhard1961,Lindhard:1963}. For germanium self-recoils, this expression corresponds to $s_e(\epsilon)=k\sqrt{\epsilon}$ with $k\simeq0.157$, as shown by the solid black curve in Fig.~\ref{fig:Se}, where $\epsilon=a_{\rm TF}E_R/(2Z^2e^2)$ and $s_e(\epsilon)=S_e(E_R)/(2\pi Z^2e^2a_{\rm TF})$ are the reduced recoil energy and electronic stopping power, respectively. Here $a_{\rm TF}$ is the TF screening length, and $Z$ is the atomic number. Lindhard et al.~\cite{Lindhard:1963} solved the cascade equation numerically for several fixed values of $k$, and a widely used approximation to these solutions is~\cite{LewinSmith1996, Barker:2012ek}
\begin{equation}
    Q_{\rm L}(E_R)=\frac{kg(\epsilon)}{1+kg(\epsilon)},\qquad
    g(\epsilon)=3\epsilon^{0.15}+0.7\epsilon^{0.6}+\epsilon\,.
    \label{eq:lindhard_qf}
\end{equation}
The two black curves in Fig.~\ref{fig:qf} compare Eq.~\eqref{eq:lindhard_qf} with our numerical solution of Eq.~\eqref{eq:lindhard_equation} for $k=0.157$. 

Although the complete derivation of the LS expression for electronic stopping was not published~\cite{Moneta1997,sigmund2014,Sigmund2008}, a similar energy dependence can be obtained from binary electron--ion scattering (BS) in a free-electron gas (FEG)~\cite{sigmund2014,PhysRevA.76.062902}. As shown in Sec.~B.1 of the Supplemental Material, the BS+FEG result can be recovered from dielectric response theory for a bare nucleus (BN) in a FEG by taking $f_1(z,0)\simeq1$. Figure~\ref{fig:Se} shows that both the LS and BN+FEG results yield $s_e\propto\sqrt{\epsilon}$ in the low-energy regime, but with substantially different proportionality coefficients. In the following, we use the dielectric-response approach as a starting point and incorporate the electronic structures of the projectile and target atoms. The LS and BS+FEG results are given in Sec.~A.2 of the Supplemental Material.

\medskip
\textbf{Electronic stopping from dielectric response.} We first consider a bare nucleus of charge $Ze$ moving with velocity $v=\sqrt{2E_R/m_N}$ through a homogeneous FEG of electron number density $\varrho$, where $m_N$ is the nuclear mass. Within linear dielectric response theory, the redistribution of the target electrons in response to the Coulomb field of the moving nucleus is described by the longitudinal dielectric function $\varepsilon(\kappa,\omega)$. The induced field exerts a retarding force on the projectile, giving rise to the electronic stopping power~\cite{Arista2014,LindhardWinther1964}
\begin{equation}
    -\left(\frac{dE}{dR}\right)_e=\frac{2Z^2e^2}{\pi v^2}\int_0^\infty\frac{d\kappa}{\kappa}\int_0^{\kappa v}d\omega\,\omega\,\operatorname{Im}\left[-\frac{1}{\varepsilon(\kappa,\omega)}\right]\,,
    \label{eq:dielectric_stopping}
\end{equation}
where $\hbar\kappa$ and $\hbar\omega$ denote the momentum and energy transferred to the electronic system, respectively. We use the zero-temperature Lindhard dielectric function described in the Supplemental Material. The electronic stopping cross section per target atom is obtained as $S_e(E_R)=-(dE/dR)_e/n_a$, where $n_a=4.41\times10^{22}~\text{atoms/cm}^3$ is the number density of target atoms. With $\varrho=Zn_a$, the resulting BN+FEG prediction exceeds the LS result by almost two orders of magnitude. This motivates the inclusion of screening effects arising from the bound electrons of the projectile. Further details are provided in Section B.1 of the Supplemental Material.

At the low recoil velocities relevant to CE$\nu$NS, the bound electrons retained by the projectile partially screen its nuclear charge. In the BK model, this screening effect is accounted for by replacing the bare nuclear charge $Ze$ with a momentum-dependent effective charge $ZeF(\kappa)$~\cite{Brandt1982}. Combining Eq.~\eqref{eq:dielectric_stopping} with the BK effective-charge correction~\cite{Brandt1982}, we obtain the electronic stopping cross section per target atom in a FEG in the low-velocity limit,
\begin{equation}
    S_e^{\rm BK+FEG}=
    \frac{4Z^2m_e^2e^4v}{3\pi\hbar^3n_a}
    \int_0^1 dz\,
    \frac{z^3F^2(2z\kappa_F)}
    {[z^2+\zeta^2f_1(z,0)]^2}\,,
    \label{eq:bk_stopping}
\end{equation}
where $\kappa_F=(3\pi^2\varrho)^{1/3}$ is the Fermi wave number, $z=\kappa/(2\kappa_F)$, $\zeta^2=(\pi a_0\kappa_F)^{-1}$, and $f_1(z,0)$ is the static Lindhard response function given in Section B.1 of the Supplemental Material. The effective-charge factor is given by $F(\kappa)=(f_{\rm ion}+\kappa^2\Lambda_p^2)/(1+\kappa^2\Lambda_p^2)$, where $\Lambda_p$ is the projectile screening length determined by its ionization fraction $f_{\rm ion}$. For the ionization fraction, we use the empirical Northcliffe relation, $f_{\rm ion}=1-\exp[-v/(Z^{2/3}v_0)]$~\cite{Ziegler1988,sigmund2014}, where $v_0=e^2/\hbar$ is the Bohr velocity. Further details of the BK model are provided in Section B.2 of the Supplemental Material.
As shown by the dash-dotted red curve in Fig.~\ref{fig:Se}, screening of the projectile nuclear charge substantially reduces the electronic stopping power relative to the BN+FEG result, but the BK+FEG result still exceeds the LS prediction.

We next relax the assumption of a uniform target, evaluating the response using the local electron density $\varrho_t(r)$ at a distance $r$ from the target nucleus. Following Eq.~(8.64) in Ref.~\cite{sigmund2014}, we write the electronic stopping cross section per target atom as
\begin{equation}
    S_e^{\rm BK+LDA}(E_R)=\int_0^\infty 4\pi r^2dr\,\varrho_t(r)\widehat{S}_e(v,\varrho_t(r))\,,
    \label{eq:lda_stopping}
\end{equation}
where $\widehat{S}_e(v,\varrho_t(r))$ denotes the electronic stopping cross section per target electron, including the BK effective-charge correction, evaluated at the local electron density $\varrho_t(r)$. Unlike the homogeneous electron gas considered in Eq.~\eqref{eq:bk_stopping}, the electron density is now spatially dependent. Thus, at a given projectile velocity, $\widehat{S}_e$ varies with the radial position $r$ through its dependence on $\varrho_t(r)$. For the electron density of the neutral target atom, we use the functional form of the BK electron distribution~\cite{Brandt1982},
\begin{equation}
    \varrho_t(r)=\frac{Z}{4\pi\Lambda_t^2r}\exp\left(-\frac{r}{\Lambda_t}\right)\,,
    \label{eq:target_density}
\end{equation}
where $\Lambda_t$ is treated as a free parameter characterizing the spatial extent of the target-electron distribution. Using the relation between the electron density and the atomic screening function through Poisson's equation~\cite{Salvat:1987zz}, we obtain
\begin{equation}
    \phi_t(r)=\exp\left(-\frac{r}{\Lambda_t}\right)\,,
    \label{eq:target_screening_function}
\end{equation}
where $\phi_t(r)$ describes the reduction of the nuclear Coulomb potential due to the surrounding electrons. The parameter $\Lambda_t$ therefore corresponds to the radial distance at which the screened Coulomb potential is reduced to $1/e$ of its unscreened value at the same distance. A larger $\Lambda_t$ corresponds to a more spatially extended electron cloud and a slower radial decay of the screening function. Further details of the calculation are provided in Section B.3 of the Supplemental Material.

As shown in Fig.~\ref{fig:Se}, incorporating both the BK correction and the LDA brings the electronic stopping power into close agreement with the LS prediction for the range $\Lambda_t=0.10$--$0.20~\text{\AA}$. The resulting electronic stopping cross section $S_e^{\rm BK+LDA}$ is used to numerically solve Eq.~\eqref{eq:lindhard_equation}. As illustrated in Fig.~\ref{fig:qf}, the QF increases with $\Lambda_t$, allowing us to infer the screening length from the measured ionization spectra.

\textbf{CE$\nu$NS measurements.} We now use the measured ionization spectra to determine the target screening length independently of the direct QF measurements. We analyze COHERENT Ge-Mini~\cite{COHERENT:2026yje} and CONUS+ runs 1~\cite{Ackermann:2025obx} and 2~\cite{Ackermann:2026bup}, using the BK+LDA calculation without the Gaussian contribution in Eq.~\eqref{eq:modified_stopping}. For each value of $\Lambda_t$, we calculate the corresponding QF within the BK+LDA framework and construct the expected ionization-energy spectra assuming the SM CE$\nu$NS cross section. We perform both individual and combined analyses of the three data sets. Details of the event spectra and statistical analysis are provided in Section C of the Supplemental Material.

Figure~\ref{fig:lambdat_1d} summarizes the best-fit values of $\Lambda_t$ and the corresponding $1\sigma$ intervals obtained from the individual and combined analyses. CONUS+ runs 1 and 2 yield $\Lambda_t=0.134^{+0.014}_{-0.013}~\text{\AA}$ and $0.151^{+0.017}_{-0.012}~\text{\AA}$, respectively, while COHERENT Ge-Mini gives $\Lambda_t=0.158^{+0.057}_{-0.033}~\text{\AA}$. The three measurements are consistent with each other at the $1\sigma$ confidence level. Combining the three data sets yields
\begin{equation}
    \Lambda_t=0.145^{+0.010}_{-0.008}~\text{\AA}\,,
    \label{eq:lambda_combined}
\end{equation}
at the $1\sigma$ confidence level.

\begin{figure}[t]
    \centering
    \includegraphics[width=\columnwidth]{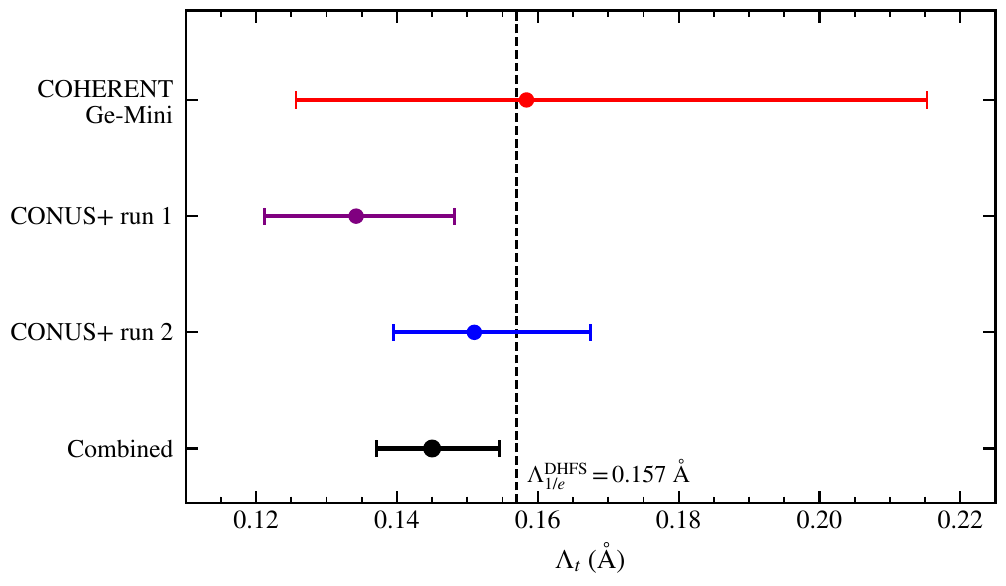}
    \caption{Target screening length from the individual and joint CE$\nu$NS fits. The points and horizontal bars denote the best-fit values and $1\sigma$ intervals for exponential screening. The vertical dashed line marks the $1/e$ radius of the independent DHFS screening function, $\Lambda_{1/e}^{\rm DHFS}=0.157~\text{\AA}$~\cite{Salvat:1987zz}.}
    \label{fig:lambdat_1d}
\end{figure}

\textbf{Comparison with atomic theory.} We compare the screening length inferred from CE$\nu$NS measurements with that obtained from the self-consistent DHFS atomic calculations of Salvat et al.~\cite{Salvat:1987zz}, in which the atomic screening function is parametrized as
\begin{equation}
    \phi_{\rm DHFS}(r)=\sum_{i=1}^{3}A_i\exp(-\alpha_i r)\,,
    \label{eq:dhfs_screening}
\end{equation}
where $\sum_i A_i=1$, and the values of $A_i$ and $\alpha_i$ for germanium are given in Table I of Ref.~\cite{Salvat:1987zz}. Using the same definition of the characteristic screening length, $\phi_{\rm DHFS}(\Lambda_{1/e})=1/e$, we obtain $\Lambda_{1/e}^{\rm DHFS}=0.157~\text{\AA}$, which is slightly above the $1\sigma$ interval inferred from CE$\nu$NS measurements.

\begin{figure}[t]
    \centering
    \includegraphics[width=\columnwidth]{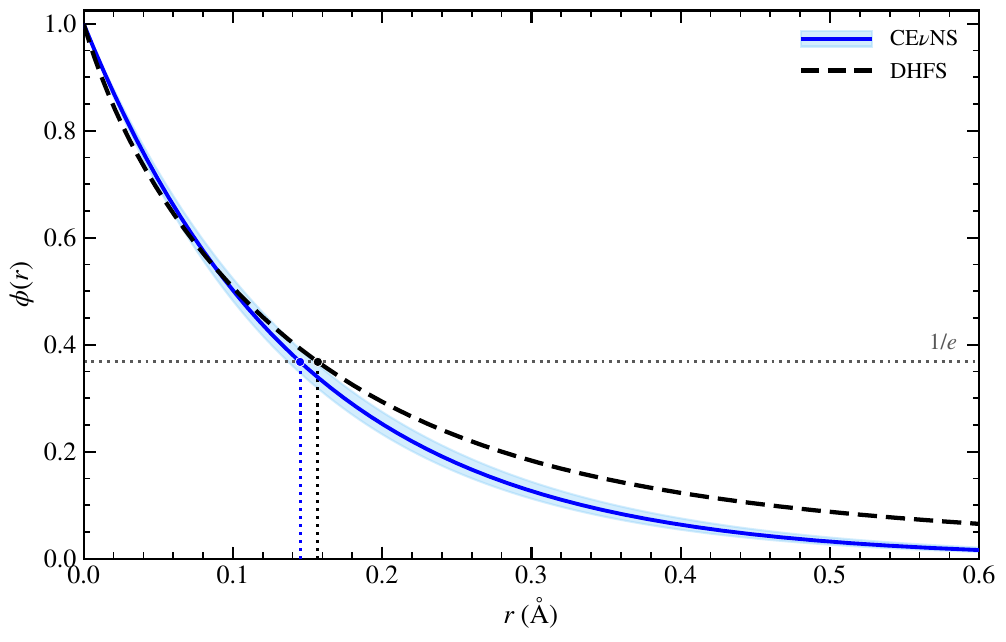}
    \caption{Comparison of the atomic screening function inferred from CE$\nu$NS measurements with the DHFS screening function for germanium~\cite{Salvat:1987zz}. The solid curve and shaded band represent the best-fit screening function and its corresponding $1\sigma$ uncertainty band, respectively, while the dashed curve represents the DHFS result. The horizontal dotted line at $\phi=1/e$ and the vertical dotted lines mark the two characteristic screening lengths.}
    \label{fig:screening_compare}
\end{figure}

As shown in Fig.~\ref{fig:screening_compare}, the two screening functions exhibit good agreement with their characteristic screening lengths. At larger radial distances, the DHFS screening function decreases more slowly because the term with the smallest decay constant dominates, a behavior that cannot be fully reproduced by our single-exponential parametrization. Nevertheless, the agreement between the characteristic screening lengths obtained from these two independent approaches highlights the potential of CE$\nu$NS measurements to probe atomic electron screening.

\textbf{Summary.}
We have related nuclear-recoil quenching in the Lindhard model to the electron distributions of the recoiling ion and the target atom. In a uniform electron gas, the stopping power of a screened Ge ion still substantially exceeds the Lindhard--Scharff estimate. We recover the scale of this estimate by evaluating the dielectric response at the local electron density of the target atom. Since electrons at different radii contribute unequally to stopping, the ionization yield depends on their spatial distribution even at fixed electron number. Solving the cascade equation numerically gives the QF as a function of $\Lambda_t$ without fitting the Lindhard parameter $k$.

Extracting the CE$\nu$NS cross section from an ionization spectrum usually requires an assumed QF. Here we use the SM cross section to infer $\Lambda_t$ from the measured spectra without using direct QF data. For exponential screening, the combined COHERENT Ge-Mini and CONUS+ data give $\Lambda_t=0.145^{+0.010}_{-0.008}~\text{\AA}$ at $1\sigma$, close to the DHFS screening radius of $0.157~\text{\AA}$. Neutrino scattering on nuclei thus provides an independent measure of the spatial extent of the atomic electron cloud.

{\it Acknowledgments.} J.~L. is supported by the National Natural Science Foundation of China under Grant No.~12275368.

\IfFileExists{prl/references.bib}{\bibliography{prl/references}}{\bibliography{references}}

\begin{thebibliography}{50}%
\makeatletter
\providecommand \@ifxundefined [1]{%
 \@ifx{#1\undefined}
}%
\providecommand \@ifnum [1]{%
 \ifnum #1\expandafter \@firstoftwo
 \else \expandafter \@secondoftwo
 \fi
}%
\providecommand \@ifx [1]{%
 \ifx #1\expandafter \@firstoftwo
 \else \expandafter \@secondoftwo
 \fi
}%
\providecommand \natexlab [1]{#1}%
\providecommand \enquote  [1]{``#1''}%
\providecommand \bibnamefont  [1]{#1}%
\providecommand \bibfnamefont [1]{#1}%
\providecommand \citenamefont [1]{#1}%
\providecommand \href@noop [0]{\@secondoftwo}%
\providecommand \href [0]{\begingroup \@sanitize@url \@href}%
\providecommand \@href[1]{\@@startlink{#1}\@@href}%
\providecommand \@@href[1]{\endgroup#1\@@endlink}%
\providecommand \@sanitize@url [0]{\catcode `\\12\catcode `\$12\catcode
  `\&12\catcode `\#12\catcode `\^12\catcode `\_12\catcode `\%12\relax}%
\providecommand \@@startlink[1]{}%
\providecommand \@@endlink[0]{}%
\providecommand \url  [0]{\begingroup\@sanitize@url \@url }%
\providecommand \@url [1]{\endgroup\@href {#1}{\urlprefix }}%
\providecommand \urlprefix  [0]{URL }%
\providecommand \Eprint [0]{\href }%
\providecommand \doibase [0]{http://dx.doi.org/}%
\providecommand \selectlanguage [0]{\@gobble}%
\providecommand \bibinfo  [0]{\@secondoftwo}%
\providecommand \bibfield  [0]{\@secondoftwo}%
\providecommand \translation [1]{[#1]}%
\providecommand \BibitemOpen [0]{}%
\providecommand \bibitemStop [0]{}%
\providecommand \bibitemNoStop [0]{.\EOS\space}%
\providecommand \EOS [0]{\spacefactor3000\relax}%
\providecommand \BibitemShut  [1]{\csname bibitem#1\endcsname}%
\let\auto@bib@innerbib\@empty
\bibitem [{\citenamefont {Adamski}\ \emph {et~al.}(2025)\citenamefont {Adamski}
  \emph {et~al.}}]{COHERENT:2024axu}%
  \BibitemOpen
  \bibfield  {author} {\bibinfo {author} {\bibfnamefont {S.}~\bibnamefont
  {Adamski}} \emph {et~al.} (\bibinfo {collaboration} {COHERENT}),\ }\href
  {\doibase 10.1103/PhysRevLett.134.231801} {\bibfield  {journal} {\bibinfo
  {journal} {Phys. Rev. Lett.}\ }\textbf {\bibinfo {volume} {134}},\ \bibinfo
  {pages} {231801} (\bibinfo {year} {2025})},\ \Eprint
  {http://arxiv.org/abs/2406.13806} {arXiv:2406.13806 [hep-ex]} \BibitemShut
  {NoStop}%
\bibitem [{\citenamefont {Ackermann}\ \emph {et~al.}(2025)\citenamefont
  {Ackermann} \emph {et~al.}}]{Ackermann:2025obx}%
  \BibitemOpen
  \bibfield  {author} {\bibinfo {author} {\bibfnamefont {N.}~\bibnamefont
  {Ackermann}} \emph {et~al.},\ }\href {\doibase 10.1038/s41586-025-09322-2}
  {\bibfield  {journal} {\bibinfo  {journal} {Nature}\ }\textbf {\bibinfo
  {volume} {643}},\ \bibinfo {pages} {1229} (\bibinfo {year} {2025})},\ \Eprint
  {http://arxiv.org/abs/2501.05206} {arXiv:2501.05206 [hep-ex]} \BibitemShut
  {NoStop}%
\bibitem [{\citenamefont {Aalseth}\ \emph {et~al.}(2013)\citenamefont {Aalseth}
  \emph {et~al.}}]{CoGeNT:2012sne}%
  \BibitemOpen
  \bibfield  {author} {\bibinfo {author} {\bibfnamefont {C.~E.}\ \bibnamefont
  {Aalseth}} \emph {et~al.} (\bibinfo {collaboration} {CoGeNT}),\ }\href
  {\doibase 10.1103/PhysRevD.88.012002} {\bibfield  {journal} {\bibinfo
  {journal} {Phys. Rev. D}\ }\textbf {\bibinfo {volume} {88}},\ \bibinfo
  {pages} {012002} (\bibinfo {year} {2013})},\ \Eprint
  {http://arxiv.org/abs/1208.5737} {arXiv:1208.5737 [astro-ph.CO]} \BibitemShut
  {NoStop}%
\bibitem [{\citenamefont {Jiang}\ \emph {et~al.}(2018)\citenamefont {Jiang}
  \emph {et~al.}}]{CDEX:2018Ge}%
  \BibitemOpen
  \bibfield  {author} {\bibinfo {author} {\bibfnamefont {H.}~\bibnamefont
  {Jiang}} \emph {et~al.} (\bibinfo {collaboration} {CDEX}),\ }\href {\doibase
  10.1103/PhysRevLett.120.241301} {\bibfield  {journal} {\bibinfo  {journal}
  {Phys. Rev. Lett.}\ }\textbf {\bibinfo {volume} {120}},\ \bibinfo {pages}
  {241301} (\bibinfo {year} {2018})},\ \Eprint
  {http://arxiv.org/abs/1802.09016} {arXiv:1802.09016 [hep-ex]} \BibitemShut
  {NoStop}%
\bibitem [{\citenamefont {Agnese}\ \emph {et~al.}(2019)\citenamefont {Agnese}
  \emph {et~al.}}]{SuperCDMS:2018gro}%
  \BibitemOpen
  \bibfield  {author} {\bibinfo {author} {\bibfnamefont {R.}~\bibnamefont
  {Agnese}} \emph {et~al.} (\bibinfo {collaboration} {SuperCDMS}),\ }\href
  {\doibase 10.1103/PhysRevD.99.062001} {\bibfield  {journal} {\bibinfo
  {journal} {Phys. Rev. D}\ }\textbf {\bibinfo {volume} {99}},\ \bibinfo
  {pages} {062001} (\bibinfo {year} {2019})},\ \Eprint
  {http://arxiv.org/abs/1808.09098} {arXiv:1808.09098 [astro-ph.CO]}
  \BibitemShut {NoStop}%
\bibitem [{\citenamefont {Lindhard}\ \emph
  {et~al.}(1963{\natexlab{a}})\citenamefont {Lindhard}, \citenamefont
  {Nielsen}, \citenamefont {Scharff},\ and\ \citenamefont
  {Thomsen}}]{Lindhard:1963}%
  \BibitemOpen
  \bibfield  {author} {\bibinfo {author} {\bibfnamefont {J.}~\bibnamefont
  {Lindhard}}, \bibinfo {author} {\bibfnamefont {V.}~\bibnamefont {Nielsen}},
  \bibinfo {author} {\bibfnamefont {M.}~\bibnamefont {Scharff}}, \ and\
  \bibinfo {author} {\bibfnamefont {P.~V.}\ \bibnamefont {Thomsen}},\
  }\href@noop {} {\bibfield  {journal} {\bibinfo  {journal} {Mat. Fys. Medd.
  Dan. Vid. Selsk.}\ }\textbf {\bibinfo {volume} {33}},\ \bibinfo {pages} {1}
  (\bibinfo {year} {1963}{\natexlab{a}})}\BibitemShut {NoStop}%
\bibitem [{\citenamefont {Barker}\ and\ \citenamefont
  {Mei}(2012)}]{Barker:2012ek}%
  \BibitemOpen
  \bibfield  {author} {\bibinfo {author} {\bibfnamefont {D.}~\bibnamefont
  {Barker}}\ and\ \bibinfo {author} {\bibfnamefont {D.~M.}\ \bibnamefont
  {Mei}},\ }\href {\doibase 10.1016/j.astropartphys.2012.08.006} {\bibfield
  {journal} {\bibinfo  {journal} {Astropart. Phys.}\ }\textbf {\bibinfo
  {volume} {38}},\ \bibinfo {pages} {1} (\bibinfo {year} {2012})},\ \Eprint
  {http://arxiv.org/abs/1203.4620} {arXiv:1203.4620 [astro-ph.IM]} \BibitemShut
  {NoStop}%
\bibitem [{\citenamefont {Sarkis}\ \emph {et~al.}(2020)\citenamefont {Sarkis},
  \citenamefont {Aguilar-Arevalo},\ and\ \citenamefont
  {D'Olivo}}]{Sarkis:2020soy}%
  \BibitemOpen
  \bibfield  {author} {\bibinfo {author} {\bibfnamefont {Y.}~\bibnamefont
  {Sarkis}}, \bibinfo {author} {\bibfnamefont {A.}~\bibnamefont
  {Aguilar-Arevalo}}, \ and\ \bibinfo {author} {\bibfnamefont {J.~C.}\
  \bibnamefont {D'Olivo}},\ }\href {\doibase 10.1103/PhysRevD.101.102001}
  {\bibfield  {journal} {\bibinfo  {journal} {Phys. Rev. D}\ }\textbf {\bibinfo
  {volume} {101}},\ \bibinfo {pages} {102001} (\bibinfo {year} {2020})},\
  \Eprint {http://arxiv.org/abs/2001.06503} {arXiv:2001.06503 [hep-ph]}
  \BibitemShut {NoStop}%
\bibitem [{\citenamefont {Colaresi}\ \emph {et~al.}(2022)\citenamefont
  {Colaresi}, \citenamefont {Collar}, \citenamefont {Hossbach}, \citenamefont
  {Lewis},\ and\ \citenamefont {Yocum}}]{Colaresi:2022obx}%
  \BibitemOpen
  \bibfield  {author} {\bibinfo {author} {\bibfnamefont {J.}~\bibnamefont
  {Colaresi}}, \bibinfo {author} {\bibfnamefont {J.~I.}\ \bibnamefont
  {Collar}}, \bibinfo {author} {\bibfnamefont {T.~W.}\ \bibnamefont
  {Hossbach}}, \bibinfo {author} {\bibfnamefont {C.~M.}\ \bibnamefont {Lewis}},
  \ and\ \bibinfo {author} {\bibfnamefont {K.~M.}\ \bibnamefont {Yocum}},\
  }\href {\doibase 10.1103/PhysRevLett.129.211802} {\bibfield  {journal}
  {\bibinfo  {journal} {Phys. Rev. Lett.}\ }\textbf {\bibinfo {volume} {129}},\
  \bibinfo {pages} {211802} (\bibinfo {year} {2022})},\ \Eprint
  {http://arxiv.org/abs/2202.09672} {arXiv:2202.09672 [hep-ex]} \BibitemShut
  {NoStop}%
\bibitem [{\citenamefont {Liao}\ \emph {et~al.}(2021)\citenamefont {Liao},
  \citenamefont {Liu},\ and\ \citenamefont {Marfatia}}]{Liao:2021yog}%
  \BibitemOpen
  \bibfield  {author} {\bibinfo {author} {\bibfnamefont {J.}~\bibnamefont
  {Liao}}, \bibinfo {author} {\bibfnamefont {H.}~\bibnamefont {Liu}}, \ and\
  \bibinfo {author} {\bibfnamefont {D.}~\bibnamefont {Marfatia}},\ }\href
  {\doibase 10.1103/PhysRevD.104.015005} {\bibfield  {journal} {\bibinfo
  {journal} {Phys. Rev. D}\ }\textbf {\bibinfo {volume} {104}},\ \bibinfo
  {pages} {015005} (\bibinfo {year} {2021})},\ \Eprint
  {http://arxiv.org/abs/2104.01811} {arXiv:2104.01811 [hep-ph]} \BibitemShut
  {NoStop}%
\bibitem [{\citenamefont {Agnese}\ \emph {et~al.}(2014)\citenamefont {Agnese}
  \emph {et~al.}}]{SuperCDMS:2013eoh}%
  \BibitemOpen
  \bibfield  {author} {\bibinfo {author} {\bibfnamefont {R.}~\bibnamefont
  {Agnese}} \emph {et~al.} (\bibinfo {collaboration} {SuperCDMS}),\ }\href
  {\doibase 10.1103/PhysRevLett.112.041302} {\bibfield  {journal} {\bibinfo
  {journal} {Phys. Rev. Lett.}\ }\textbf {\bibinfo {volume} {112}},\ \bibinfo
  {pages} {041302} (\bibinfo {year} {2014})},\ \Eprint
  {http://arxiv.org/abs/1309.3259} {arXiv:1309.3259 [physics.ins-det]}
  \BibitemShut {NoStop}%
\bibitem [{\citenamefont {Jones}\ and\ \citenamefont
  {Kraner}(1971)}]{jones1971}%
  \BibitemOpen
  \bibfield  {author} {\bibinfo {author} {\bibfnamefont {K.~W.}\ \bibnamefont
  {Jones}}\ and\ \bibinfo {author} {\bibfnamefont {H.~W.}\ \bibnamefont
  {Kraner}},\ }\href {\doibase 10.1103/PhysRevC.4.125} {\bibfield  {journal}
  {\bibinfo  {journal} {Phys. Rev. C}\ }\textbf {\bibinfo {volume} {4}},\
  \bibinfo {pages} {125} (\bibinfo {year} {1971})}\BibitemShut {NoStop}%
\bibitem [{\citenamefont {Jones}\ and\ \citenamefont
  {Kraner}(1975)}]{jones1975}%
  \BibitemOpen
  \bibfield  {author} {\bibinfo {author} {\bibfnamefont {K.~W.}\ \bibnamefont
  {Jones}}\ and\ \bibinfo {author} {\bibfnamefont {H.~W.}\ \bibnamefont
  {Kraner}},\ }\href {\doibase 10.1103/PhysRevA.11.1347} {\bibfield  {journal}
  {\bibinfo  {journal} {Phys. Rev. A}\ }\textbf {\bibinfo {volume} {11}},\
  \bibinfo {pages} {1347} (\bibinfo {year} {1975})}\BibitemShut {NoStop}%
\bibitem [{\citenamefont {Messous}\ \emph {et~al.}(1995)\citenamefont {Messous}
  \emph {et~al.}}]{MESSOUS1995361}%
  \BibitemOpen
  \bibfield  {author} {\bibinfo {author} {\bibfnamefont {Y.}~\bibnamefont
  {Messous}} \emph {et~al.},\ }\href {\doibase
  https://doi.org/10.1016/0927-6505(95)00007-4} {\bibfield  {journal} {\bibinfo
   {journal} {Astroparticle Physics}\ }\textbf {\bibinfo {volume} {3}},\
  \bibinfo {pages} {361} (\bibinfo {year} {1995})}\BibitemShut {NoStop}%
\bibitem [{\citenamefont {Ruan}(2011)}]{ruan2011gerda}%
  \BibitemOpen
  \bibfield  {author} {\bibinfo {author} {\bibfnamefont {X.}~\bibnamefont
  {Ruan}},\ }\href {https://wwwgerda.mpp.mpg.de/symp/20_Ruan.pdf} {\enquote
  {\bibinfo {title} {Nuclear recoil quenching factor measurement for hpge
  detector},}\ }\bibinfo {howpublished} {Conference presentation, Tsinghua
  University, Beijing} (\bibinfo {year} {2011})\BibitemShut {NoStop}%
\bibitem [{\citenamefont {Collar}\ \emph {et~al.}(2021)\citenamefont {Collar},
  \citenamefont {Kavner},\ and\ \citenamefont {Lewis}}]{Collar:2021fcl}%
  \BibitemOpen
  \bibfield  {author} {\bibinfo {author} {\bibfnamefont {J.~I.}\ \bibnamefont
  {Collar}}, \bibinfo {author} {\bibfnamefont {A.~R.~L.}\ \bibnamefont
  {Kavner}}, \ and\ \bibinfo {author} {\bibfnamefont {C.~M.}\ \bibnamefont
  {Lewis}},\ }\href {\doibase 10.1103/PhysRevD.103.122003} {\bibfield
  {journal} {\bibinfo  {journal} {Phys. Rev. D}\ }\textbf {\bibinfo {volume}
  {103}},\ \bibinfo {pages} {122003} (\bibinfo {year} {2021})},\ \Eprint
  {http://arxiv.org/abs/2102.10089} {arXiv:2102.10089 [nucl-ex]} \BibitemShut
  {NoStop}%
\bibitem [{\citenamefont {Bonhomme}\ \emph {et~al.}(2022)\citenamefont
  {Bonhomme} \emph {et~al.}}]{Bonhomme:2022lcz}%
  \BibitemOpen
  \bibfield  {author} {\bibinfo {author} {\bibfnamefont {A.}~\bibnamefont
  {Bonhomme}} \emph {et~al.},\ }\href {\doibase
  10.1140/epjc/s10052-022-10768-1} {\bibfield  {journal} {\bibinfo  {journal}
  {Eur. Phys. J. C}\ }\textbf {\bibinfo {volume} {82}},\ \bibinfo {pages} {815}
  (\bibinfo {year} {2022})},\ \Eprint {http://arxiv.org/abs/2202.03754}
  {arXiv:2202.03754 [physics.ins-det]} \BibitemShut {NoStop}%
\bibitem [{\citenamefont {Kavner}\ and\ \citenamefont
  {Jovanovic}(2024)}]{kavner2024}%
  \BibitemOpen
  \bibfield  {author} {\bibinfo {author} {\bibfnamefont {A.~R.~L.}\
  \bibnamefont {Kavner}}\ and\ \bibinfo {author} {\bibfnamefont
  {I.}~\bibnamefont {Jovanovic}},\ }\href {\doibase
  10.1103/PhysRevD.110.083043} {\bibfield  {journal} {\bibinfo  {journal}
  {Phys. Rev. D}\ }\textbf {\bibinfo {volume} {110}},\ \bibinfo {pages}
  {083043} (\bibinfo {year} {2024})},\ \Eprint
  {http://arxiv.org/abs/2405.10405} {arXiv:2405.10405 [physics.ins-det]}
  \BibitemShut {NoStop}%
\bibitem [{\citenamefont {Kavner}\ \emph {et~al.}(2026)\citenamefont {Kavner}
  \emph {et~al.}}]{Kavner:2026ktt}%
  \BibitemOpen
  \bibfield  {author} {\bibinfo {author} {\bibfnamefont {A.~R.~L.}\
  \bibnamefont {Kavner}} \emph {et~al.},\ }\href@noop {} {\  (\bibinfo {year}
  {2026})},\ \Eprint {http://arxiv.org/abs/2609.20848} {arXiv:2609.20848
  [physics.ins-det]} \BibitemShut {NoStop}%
\bibitem [{\citenamefont {Simon}\ \emph {et~al.}(2003)\citenamefont {Simon}
  \emph {et~al.}}]{Simon:2003SICANE}%
  \BibitemOpen
  \bibfield  {author} {\bibinfo {author} {\bibfnamefont {E.}~\bibnamefont
  {Simon}} \emph {et~al.},\ }\href {\doibase 10.1016/S0168-9002(03)01438-4}
  {\bibfield  {journal} {\bibinfo  {journal} {Nucl. Instrum. Meth. A}\ }\textbf
  {\bibinfo {volume} {507}},\ \bibinfo {pages} {643} (\bibinfo {year}
  {2003})},\ \Eprint {http://arxiv.org/abs/astro-ph/0212491}
  {arXiv:astro-ph/0212491} \BibitemShut {NoStop}%
\bibitem [{\citenamefont {Akimov}\ \emph {et~al.}(2017)\citenamefont {Akimov}
  \emph {et~al.}}]{COHERENT:2017ipa}%
  \BibitemOpen
  \bibfield  {author} {\bibinfo {author} {\bibfnamefont {D.}~\bibnamefont
  {Akimov}} \emph {et~al.} (\bibinfo {collaboration} {COHERENT}),\ }\href
  {\doibase 10.1126/science.aao0990} {\bibfield  {journal} {\bibinfo  {journal}
  {Science}\ }\textbf {\bibinfo {volume} {357}},\ \bibinfo {pages} {1123}
  (\bibinfo {year} {2017})},\ \Eprint {http://arxiv.org/abs/1708.01294}
  {arXiv:1708.01294 [nucl-ex]} \BibitemShut {NoStop}%
\bibitem [{\citenamefont {Akimov}\ \emph {et~al.}(2021)\citenamefont {Akimov}
  \emph {et~al.}}]{COHERENT:2020iec}%
  \BibitemOpen
  \bibfield  {author} {\bibinfo {author} {\bibfnamefont {D.}~\bibnamefont
  {Akimov}} \emph {et~al.} (\bibinfo {collaboration} {COHERENT}),\ }\href
  {\doibase 10.1103/PhysRevLett.126.012002} {\bibfield  {journal} {\bibinfo
  {journal} {Phys. Rev. Lett.}\ }\textbf {\bibinfo {volume} {126}},\ \bibinfo
  {pages} {012002} (\bibinfo {year} {2021})},\ \Eprint
  {http://arxiv.org/abs/2003.10630} {arXiv:2003.10630 [nucl-ex]} \BibitemShut
  {NoStop}%
\bibitem [{\citenamefont {Akimov}\ \emph {et~al.}(2022)\citenamefont {Akimov}
  \emph {et~al.}}]{COHERENT:2021xmm}%
  \BibitemOpen
  \bibfield  {author} {\bibinfo {author} {\bibfnamefont {D.}~\bibnamefont
  {Akimov}} \emph {et~al.} (\bibinfo {collaboration} {COHERENT}),\ }\href
  {\doibase 10.1103/PhysRevLett.129.081801} {\bibfield  {journal} {\bibinfo
  {journal} {Phys. Rev. Lett.}\ }\textbf {\bibinfo {volume} {129}},\ \bibinfo
  {pages} {081801} (\bibinfo {year} {2022})},\ \Eprint
  {http://arxiv.org/abs/2110.07730} {arXiv:2110.07730 [hep-ex]} \BibitemShut
  {NoStop}%
\bibitem [{\citenamefont {Bo}\ \emph {et~al.}(2024)\citenamefont {Bo} \emph
  {et~al.}}]{PandaX:2024muv}%
  \BibitemOpen
  \bibfield  {author} {\bibinfo {author} {\bibfnamefont {Z.}~\bibnamefont {Bo}}
  \emph {et~al.} (\bibinfo {collaboration} {PandaX}),\ }\href {\doibase
  10.1103/PhysRevLett.133.191001} {\bibfield  {journal} {\bibinfo  {journal}
  {Phys. Rev. Lett.}\ }\textbf {\bibinfo {volume} {133}},\ \bibinfo {pages}
  {191001} (\bibinfo {year} {2024})},\ \Eprint
  {http://arxiv.org/abs/2407.10892} {arXiv:2407.10892 [hep-ex]} \BibitemShut
  {NoStop}%
\bibitem [{\citenamefont {Aprile}\ \emph {et~al.}(2024)\citenamefont {Aprile}
  \emph {et~al.}}]{XENON:2024ijk}%
  \BibitemOpen
  \bibfield  {author} {\bibinfo {author} {\bibfnamefont {E.}~\bibnamefont
  {Aprile}} \emph {et~al.} (\bibinfo {collaboration} {XENON}),\ }\href
  {\doibase 10.1103/PhysRevLett.133.191002} {\bibfield  {journal} {\bibinfo
  {journal} {Phys. Rev. Lett.}\ }\textbf {\bibinfo {volume} {133}},\ \bibinfo
  {pages} {191002} (\bibinfo {year} {2024})},\ \Eprint
  {http://arxiv.org/abs/2408.02877} {arXiv:2408.02877 [hep-ex]} \BibitemShut
  {NoStop}%
\bibitem [{\citenamefont {Adhikari}\ \emph {et~al.}(2026)\citenamefont
  {Adhikari} \emph {et~al.}}]{COHERENT:2026yje}%
  \BibitemOpen
  \bibfield  {author} {\bibinfo {author} {\bibfnamefont {M.}~\bibnamefont
  {Adhikari}} \emph {et~al.} (\bibinfo {collaboration} {COHERENT}),\
  }\href@noop {} {\  (\bibinfo {year} {2026})},\ \Eprint
  {http://arxiv.org/abs/2603.17951} {arXiv:2603.17951 [hep-ex]} \BibitemShut
  {NoStop}%
\bibitem [{\citenamefont {Ackermann}\ \emph {et~al.}(2026)\citenamefont
  {Ackermann} \emph {et~al.}}]{Ackermann:2026bup}%
  \BibitemOpen
  \bibfield  {author} {\bibinfo {author} {\bibfnamefont {N.}~\bibnamefont
  {Ackermann}} \emph {et~al.},\ }\href@noop {} {\  (\bibinfo {year} {2026})},\
  \Eprint {http://arxiv.org/abs/2610.37345} {arXiv:2610.37345 [hep-ex]}
  \BibitemShut {NoStop}%
\bibitem [{\citenamefont {Liao}\ \emph {et~al.}(2022)\citenamefont {Liao},
  \citenamefont {Liu},\ and\ \citenamefont {Marfatia}}]{Liao:2022hno}%
  \BibitemOpen
  \bibfield  {author} {\bibinfo {author} {\bibfnamefont {J.}~\bibnamefont
  {Liao}}, \bibinfo {author} {\bibfnamefont {H.}~\bibnamefont {Liu}}, \ and\
  \bibinfo {author} {\bibfnamefont {D.}~\bibnamefont {Marfatia}},\ }\href
  {\doibase 10.1103/PhysRevD.106.L031702} {\bibfield  {journal} {\bibinfo
  {journal} {Phys. Rev. D}\ }\textbf {\bibinfo {volume} {106}},\ \bibinfo
  {pages} {L031702} (\bibinfo {year} {2022})},\ \Eprint
  {http://arxiv.org/abs/2202.10622} {arXiv:2202.10622 [hep-ph]} \BibitemShut
  {NoStop}%
\bibitem [{\citenamefont {De~Romeri}\ \emph {et~al.}(2026)\citenamefont
  {De~Romeri}, \citenamefont {Duque}, \citenamefont {Papoulias}, \citenamefont
  {Sanchez~Garcia},\ and\ \citenamefont {Ternes}}]{DeRomeri:2026dac}%
  \BibitemOpen
  \bibfield  {author} {\bibinfo {author} {\bibfnamefont {V.}~\bibnamefont
  {De~Romeri}}, \bibinfo {author} {\bibfnamefont {L.}~\bibnamefont {Duque}},
  \bibinfo {author} {\bibfnamefont {D.~K.}\ \bibnamefont {Papoulias}}, \bibinfo
  {author} {\bibfnamefont {G.}~\bibnamefont {Sanchez~Garcia}}, \ and\ \bibinfo
  {author} {\bibfnamefont {C.~A.}\ \bibnamefont {Ternes}},\ }\href {\doibase
  10.1007/JHEP08(2026)077} {\bibfield  {journal} {\bibinfo  {journal} {JHEP}\
  }\textbf {\bibinfo {volume} {08}},\ \bibinfo {pages} {077} (\bibinfo {year}
  {2026})},\ \Eprint {http://arxiv.org/abs/2605.27121} {arXiv:2605.27121
  [hep-ph]} \BibitemShut {NoStop}%
\bibitem [{\citenamefont {Lindhard}\ and\ \citenamefont
  {Scharff}(1961)}]{Lindhard1961}%
  \BibitemOpen
  \bibfield  {author} {\bibinfo {author} {\bibfnamefont {J.}~\bibnamefont
  {Lindhard}}\ and\ \bibinfo {author} {\bibfnamefont {M.}~\bibnamefont
  {Scharff}},\ }\href {\doibase 10.1103/PhysRev.124.128} {\bibfield  {journal}
  {\bibinfo  {journal} {Physical Review}\ }\textbf {\bibinfo {volume} {124}},\
  \bibinfo {pages} {128} (\bibinfo {year} {1961})}\BibitemShut {NoStop}%
\bibitem [{\citenamefont {Ziegler}(1988)}]{Ziegler1988}%
  \BibitemOpen
  \bibfield  {author} {\bibinfo {author} {\bibfnamefont {J.~F.}\ \bibnamefont
  {Ziegler}},\ }in\ \href@noop {} {\emph {\bibinfo {booktitle} {Ion
  Implantation: Science and Technology}}}\ (\bibinfo  {publisher} {Academic
  Press},\ \bibinfo {year} {1988})\ pp.\ \bibinfo {pages} {3--61}\BibitemShut
  {NoStop}%
\bibitem [{\citenamefont {Ackermann}\ \emph {et~al.}(2024)\citenamefont
  {Ackermann} \emph {et~al.}}]{CONUSCollaboration:2024kvo}%
  \BibitemOpen
  \bibfield  {author} {\bibinfo {author} {\bibfnamefont {N.}~\bibnamefont
  {Ackermann}} \emph {et~al.} (\bibinfo {collaboration} {(CONUS
  Collaboration)*, CONUS}),\ }\href {\doibase 10.1103/PhysRevLett.133.251802}
  {\bibfield  {journal} {\bibinfo  {journal} {Phys. Rev. Lett.}\ }\textbf
  {\bibinfo {volume} {133}},\ \bibinfo {pages} {251802} (\bibinfo {year}
  {2024})},\ \Eprint {http://arxiv.org/abs/2401.07684} {arXiv:2401.07684
  [hep-ex]} \BibitemShut {NoStop}%
\bibitem [{\citenamefont {Singh}\ \emph {et~al.}(2026)\citenamefont {Singh}
  \emph {et~al.}}]{TEXONO:2026eyr}%
  \BibitemOpen
  \bibfield  {author} {\bibinfo {author} {\bibfnamefont {M.~K.}\ \bibnamefont
  {Singh}} \emph {et~al.} (\bibinfo {collaboration} {TEXONO}),\ }\href@noop {}
  {\  (\bibinfo {year} {2026})},\ \Eprint {http://arxiv.org/abs/2606.16864}
  {arXiv:2606.16864 [hep-ex]} \BibitemShut {NoStop}%
\bibitem [{\citenamefont {Sorensen}(2015)}]{Sorensen:2014sla}%
  \BibitemOpen
  \bibfield  {author} {\bibinfo {author} {\bibfnamefont {P.}~\bibnamefont
  {Sorensen}},\ }\href {\doibase 10.1103/PhysRevD.91.083509} {\bibfield
  {journal} {\bibinfo  {journal} {Phys. Rev. D}\ }\textbf {\bibinfo {volume}
  {91}},\ \bibinfo {pages} {083509} (\bibinfo {year} {2015})},\ \Eprint
  {http://arxiv.org/abs/1412.3028} {arXiv:1412.3028 [astro-ph.IM]} \BibitemShut
  {NoStop}%
\bibitem [{\citenamefont {Atzori~Corona}\ \emph {et~al.}(2026)\citenamefont
  {Atzori~Corona}, \citenamefont {Cadeddu}, \citenamefont {Cargioli},
  \citenamefont {Cerulli}, \citenamefont {Co'}, \citenamefont {Dordei},
  \citenamefont {Giunti},\ and\ \citenamefont
  {Pavarani}}]{AtzoriCorona:2026wbu}%
  \BibitemOpen
  \bibfield  {author} {\bibinfo {author} {\bibfnamefont {M.}~\bibnamefont
  {Atzori~Corona}}, \bibinfo {author} {\bibfnamefont {M.}~\bibnamefont
  {Cadeddu}}, \bibinfo {author} {\bibfnamefont {N.}~\bibnamefont {Cargioli}},
  \bibinfo {author} {\bibfnamefont {R.}~\bibnamefont {Cerulli}}, \bibinfo
  {author} {\bibfnamefont {G.}~\bibnamefont {Co'}}, \bibinfo {author}
  {\bibfnamefont {F.}~\bibnamefont {Dordei}}, \bibinfo {author} {\bibfnamefont
  {C.}~\bibnamefont {Giunti}}, \ and\ \bibinfo {author} {\bibfnamefont
  {R.}~\bibnamefont {Pavarani}},\ }\href {\doibase
  10.1016/j.nuclphysb.2026.117635} {\bibfield  {journal} {\bibinfo  {journal}
  {Nucl. Phys. B}\ }\textbf {\bibinfo {volume} {1031}},\ \bibinfo {pages}
  {117635} (\bibinfo {year} {2026})},\ \Eprint
  {http://arxiv.org/abs/2605.07975} {arXiv:2605.07975 [hep-ph]} \BibitemShut
  {NoStop}%
\bibitem [{\citenamefont {Moneta}(1997)}]{Moneta1997}%
  \BibitemOpen
  \bibfield  {author} {\bibinfo {author} {\bibfnamefont {M.}~\bibnamefont
  {Moneta}},\ }\href {\doibase 10.12693/APhysPolA.92.1169} {\bibfield
  {journal} {\bibinfo  {journal} {Acta Phys. Pol. A}\ }\textbf {\bibinfo
  {volume} {92}},\ \bibinfo {pages} {1169} (\bibinfo {year}
  {1997})}\BibitemShut {NoStop}%
\bibitem [{\citenamefont {Sigmund}(2014)}]{sigmund2014}%
  \BibitemOpen
  \bibfield  {author} {\bibinfo {author} {\bibfnamefont {P.}~\bibnamefont
  {Sigmund}},\ }\href@noop {} {\emph {\bibinfo {title} {Particle Penetration
  and Radiation Effects, Volume 2: Penetration of Atomic and Molecular
  Ions}}},\ \bibinfo {series} {Springer Series in Solid-State Sciences}, Vol.\
  \bibinfo {volume} {179}\ (\bibinfo  {publisher} {Springer},\ \bibinfo {year}
  {2014})\BibitemShut {NoStop}%
\bibitem [{\citenamefont {Sigmund}(2008)}]{Sigmund2008}%
  \BibitemOpen
  \bibfield  {author} {\bibinfo {author} {\bibfnamefont {P.}~\bibnamefont
  {Sigmund}},\ }\href {\doibase 10.3103/S1062873808050018} {\bibfield
  {journal} {\bibinfo  {journal} {Bull. Russ. Acad. Sci. Phys.}\ }\textbf
  {\bibinfo {volume} {72}},\ \bibinfo {pages} {569} (\bibinfo {year}
  {2008})}\BibitemShut {NoStop}%
\bibitem [{\citenamefont {Brandt}\ and\ \citenamefont
  {Kitagawa}(1982)}]{Brandt1982}%
  \BibitemOpen
  \bibfield  {author} {\bibinfo {author} {\bibfnamefont {W.}~\bibnamefont
  {Brandt}}\ and\ \bibinfo {author} {\bibfnamefont {M.}~\bibnamefont
  {Kitagawa}},\ }\href {\doibase 10.1103/PhysRevB.25.5631} {\bibfield
  {journal} {\bibinfo  {journal} {Physical Review B}\ }\textbf {\bibinfo
  {volume} {25}},\ \bibinfo {pages} {5631} (\bibinfo {year}
  {1982})}\BibitemShut {NoStop}%
\bibitem [{\citenamefont {Salvat}\ \emph {et~al.}(1987)\citenamefont {Salvat},
  \citenamefont {Mart{\'i}nez}, \citenamefont {Mayol},\ and\ \citenamefont
  {Parellada}}]{Salvat:1987zz}%
  \BibitemOpen
  \bibfield  {author} {\bibinfo {author} {\bibfnamefont {F.}~\bibnamefont
  {Salvat}}, \bibinfo {author} {\bibfnamefont {J.~D.}\ \bibnamefont
  {Mart{\'i}nez}}, \bibinfo {author} {\bibfnamefont {R.}~\bibnamefont {Mayol}},
  \ and\ \bibinfo {author} {\bibfnamefont {J.}~\bibnamefont {Parellada}},\
  }\href {\doibase 10.1103/PhysRevA.36.467} {\bibfield  {journal} {\bibinfo
  {journal} {Phys. Rev. A}\ }\textbf {\bibinfo {volume} {36}},\ \bibinfo
  {pages} {467} (\bibinfo {year} {1987})}\BibitemShut {NoStop}%
\bibitem [{\citenamefont {Winterbon}\ \emph {et~al.}(1970)\citenamefont
  {Winterbon}, \citenamefont {Sigmund},\ and\ \citenamefont
  {Sanders}}]{Winterbon1970}%
  \BibitemOpen
  \bibfield  {author} {\bibinfo {author} {\bibfnamefont {K.~B.}\ \bibnamefont
  {Winterbon}}, \bibinfo {author} {\bibfnamefont {P.}~\bibnamefont {Sigmund}},
  \ and\ \bibinfo {author} {\bibfnamefont {J.-B.}\ \bibnamefont {Sanders}},\
  }\href@noop {} {\bibfield  {journal} {\bibinfo  {journal} {K. Dan. Vidensk.
  Selsk. Mat.-Fys. Medd.}\ }\textbf {\bibinfo {volume} {37}},\ \bibinfo {pages}
  {5} (\bibinfo {year} {1970})}\BibitemShut {NoStop}%
\bibitem [{\citenamefont {Lindhard}\ \emph {et~al.}(1968)\citenamefont
  {Lindhard}, \citenamefont {Nielsen},\ and\ \citenamefont
  {Scharff}}]{Lindhard1968}%
  \BibitemOpen
  \bibfield  {author} {\bibinfo {author} {\bibfnamefont {J.}~\bibnamefont
  {Lindhard}}, \bibinfo {author} {\bibfnamefont {V.}~\bibnamefont {Nielsen}}, \
  and\ \bibinfo {author} {\bibfnamefont {M.}~\bibnamefont {Scharff}},\
  }\href@noop {} {\bibfield  {journal} {\bibinfo  {journal} {Mat. Fys. Medd.
  Dan. Vid. Selsk.}\ }\textbf {\bibinfo {volume} {36}} (\bibinfo {year}
  {1968})}\BibitemShut {NoStop}%
\bibitem [{\citenamefont {Lewin}\ and\ \citenamefont
  {Smith}(1996)}]{LewinSmith1996}%
  \BibitemOpen
  \bibfield  {author} {\bibinfo {author} {\bibfnamefont {J.~D.}\ \bibnamefont
  {Lewin}}\ and\ \bibinfo {author} {\bibfnamefont {P.~F.}\ \bibnamefont
  {Smith}},\ }\href {\doibase 10.1016/S0927-6505(96)00047-3} {\bibfield
  {journal} {\bibinfo  {journal} {Astropart. Phys.}\ }\textbf {\bibinfo
  {volume} {6}},\ \bibinfo {pages} {87} (\bibinfo {year} {1996})}\BibitemShut
  {NoStop}%
\bibitem [{\citenamefont {Arista}\ and\ \citenamefont
  {Sigmund}(2007)}]{PhysRevA.76.062902}%
  \BibitemOpen
  \bibfield  {author} {\bibinfo {author} {\bibfnamefont {N.~R.}\ \bibnamefont
  {Arista}}\ and\ \bibinfo {author} {\bibfnamefont {P.}~\bibnamefont
  {Sigmund}},\ }\href {\doibase 10.1103/PhysRevA.76.062902} {\bibfield
  {journal} {\bibinfo  {journal} {Phys. Rev. A}\ }\textbf {\bibinfo {volume}
  {76}},\ \bibinfo {pages} {062902} (\bibinfo {year} {2007})}\BibitemShut
  {NoStop}%
\bibitem [{\citenamefont {Fern{\'a}ndez-Varea}\ and\ \citenamefont
  {Arista}(2014)}]{Arista2014}%
  \BibitemOpen
  \bibfield  {author} {\bibinfo {author} {\bibfnamefont {J.~M.}\ \bibnamefont
  {Fern{\'a}ndez-Varea}}\ and\ \bibinfo {author} {\bibfnamefont {N.~R.}\
  \bibnamefont {Arista}},\ }\href {\doibase 10.1016/j.radphyschem.2013.08.015}
  {\bibfield  {journal} {\bibinfo  {journal} {Radiation Physics and Chemistry}\
  }\textbf {\bibinfo {volume} {96}},\ \bibinfo {pages} {88} (\bibinfo {year}
  {2014})}\BibitemShut {NoStop}%
\bibitem [{\citenamefont {Lindhard}\ and\ \citenamefont
  {Winther}(1964)}]{LindhardWinther1964}%
  \BibitemOpen
  \bibfield  {author} {\bibinfo {author} {\bibfnamefont {J.}~\bibnamefont
  {Lindhard}}\ and\ \bibinfo {author} {\bibfnamefont {A.}~\bibnamefont
  {Winther}},\ }\href@noop {} {\bibfield  {journal} {\bibinfo  {journal} {Mat.
  Fys. Medd. Dan. Vid. Selsk.}\ }\textbf {\bibinfo {volume} {34}} (\bibinfo
  {year} {1964})}\BibitemShut {NoStop}%
\bibitem [{\citenamefont {Wang}\ \emph {et~al.}()\citenamefont {Wang},
  \citenamefont {Zhang},\ and\ \citenamefont {Liao}}]{companion}%
  \BibitemOpen
  \bibfield  {author} {\bibinfo {author} {\bibfnamefont {S.}~\bibnamefont
  {Wang}}, \bibinfo {author} {\bibfnamefont {J.}~\bibnamefont {Zhang}}, \ and\
  \bibinfo {author} {\bibfnamefont {J.}~\bibnamefont {Liao}},\ }\href@noop {}
  {}\bibinfo {note} {In preparation}\BibitemShut {NoStop}%
\bibitem [{\citenamefont {Lindhard}\ \emph
  {et~al.}(1963{\natexlab{b}})\citenamefont {Lindhard}, \citenamefont
  {Scharff},\ and\ \citenamefont {Schi{\o}tt}}]{lindhard1963b}%
  \BibitemOpen
  \bibfield  {author} {\bibinfo {author} {\bibfnamefont {J.}~\bibnamefont
  {Lindhard}}, \bibinfo {author} {\bibfnamefont {M.}~\bibnamefont {Scharff}}, \
  and\ \bibinfo {author} {\bibfnamefont {H.~E.}\ \bibnamefont {Schi{\o}tt}},\
  }\href@noop {} {\bibfield  {journal} {\bibinfo  {journal} {Mat. Fys. Medd.
  Dan. Vid. Selsk.}\ }\textbf {\bibinfo {volume} {33}} (\bibinfo {year}
  {1963}{\natexlab{b}})}\BibitemShut {NoStop}%
\bibitem [{\citenamefont {Sigmund}\ and\ \citenamefont
  {Schinner}(2019)}]{Sigmund:2019}%
  \BibitemOpen
  \bibfield  {author} {\bibinfo {author} {\bibfnamefont {P.}~\bibnamefont
  {Sigmund}}\ and\ \bibinfo {author} {\bibfnamefont {A.}~\bibnamefont
  {Schinner}},\ }\href {\doibase 10.1016/j.nimb.2018.10.031} {\bibfield
  {journal} {\bibinfo  {journal} {Nucl. Instrum. Meth. B}\ }\textbf {\bibinfo
  {volume} {440}},\ \bibinfo {pages} {41} (\bibinfo {year} {2019})}\BibitemShut
  {NoStop}%
\bibitem [{\citenamefont {Mathar}\ and\ \citenamefont
  {Posselt}(1995)}]{MatharPosselt1995}%
  \BibitemOpen
  \bibfield  {author} {\bibinfo {author} {\bibfnamefont {R.~J.}\ \bibnamefont
  {Mathar}}\ and\ \bibinfo {author} {\bibfnamefont {M.}~\bibnamefont
  {Posselt}},\ }\href {\doibase 10.1103/PhysRevB.51.107} {\bibfield  {journal}
  {\bibinfo  {journal} {Phys. Rev. B}\ }\textbf {\bibinfo {volume} {51}},\
  \bibinfo {pages} {107} (\bibinfo {year} {1995})}\BibitemShut {NoStop}%
\end{thebibliography}%

\clearpage
\onecolumngrid

\begin{center}
    \textbf{End Matter}
\end{center}
\twocolumngrid
\setcounter{equation}{0}
\renewcommand{\theequation}{A\arabic{equation}}
\noindent
\textbf{Excess ionization at low recoil energies.} As shown in Fig.~\ref{fig:qf}, increasing $\Lambda_t$ raises the QF over the entire recoil-energy range. Varying $\Lambda_t$ alone therefore makes it difficult to reproduce the enhanced ionization yields reported at sub-keV recoil energies~\cite{Collar:2021fcl,kavner2024} without overestimating the yields at higher energies. To investigate the effect of a localized enhancement of electronic stopping on the QF, we introduce a phenomenological Gaussian contribution to the electronic stopping cross section,
\begin{equation}
    S_e^{\rm mod}(E_R)=S_e^{\rm BK+LDA}(E_R)
    +A_G\exp\left[-\frac{(E_R-E_0)^2}{2\sigma^2}\right]\,,
    \label{eq:modified_stopping}
\end{equation}
where $A_G$, $E_0$, and $\sigma$ denote the amplitude, central recoil energy, and standard deviation of the Gaussian contribution, respectively. We use Eq.~\eqref{eq:modified_stopping} for both recoiling atoms at every step of the cascade in Eq.~\eqref{eq:lindhard_equation}.

\begin{figure}[t]
    \centering
    \includegraphics[width=\linewidth]{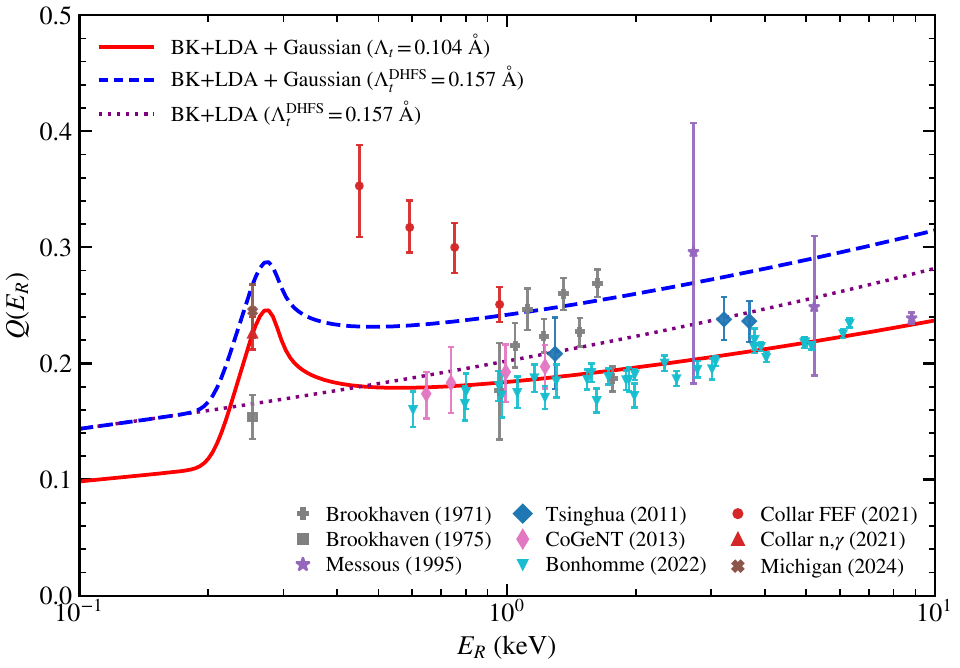}
    \caption{Ionization QF in germanium with and without the Gaussian contribution to electronic stopping in Eq.~\eqref{eq:modified_stopping}. The solid red curve represents the four-parameter best fit to the direct QF measurements, with $\Lambda_t=0.104~\text{\AA}$. The dashed blue curve keeps the Gaussian parameters at their best-fit values but sets $\Lambda_t=\Lambda_{1/e}^{\rm DHFS}=0.157~\text{\AA}$. The dotted purple curve represents the unmodified BK+LDA prediction with the same DHFS screening length. Direct QF measurements are shown for comparison~\cite{jones1971,jones1975,MESSOUS1995361,ruan2011gerda,CoGeNT:2012sne,Collar:2021fcl,Bonhomme:2022lcz,kavner2024,Kavner:2026ktt}.}
    \label{fig:qf_gaussian}
\end{figure}

We fit 47 direct QF measurements from Refs.~\cite{MESSOUS1995361,ruan2011gerda,CoGeNT:2012sne,Collar:2021fcl,Bonhomme:2022lcz,kavner2024}, varying all four parameters $\Lambda_t$, $A_G$, $E_0$, and $\sigma$ simultaneously. The Brookhaven measurements~\cite{jones1971,jones1975} are shown for comparison but are not included in the fit. For the same data set, the conventional Lindhard prediction with $k=0.157$ yields $\chi^2_{\rm L}=267.9$. The modified BK+LDA model gives a minimum $\chi^2_{\rm mod}=161.6$ at $\Lambda_t=0.104~\text{\AA}$, $A_G=1148~{\rm eV}\cdot\text{\AA}^2$, $E_0=245~{\rm eV}$, and $\sigma=19~{\rm eV}$. At $E_R=E_0$, the added term is $32.8$ times the BK+LDA cross section of $35~{\rm eV}\cdot\text{\AA}^2$ at the fitted $\Lambda_t$. The resulting QF is shown by the solid red curve in Fig.~\ref{fig:qf_gaussian}. The screening length $\Lambda_t=0.104~\text{\AA}$ preferred by the modified BK+LDA model is considerably smaller than the value of $0.145~\text{\AA}$ inferred independently from CE$\nu$NS measurements using the unmodified BK+LDA model. To understand the effect of the Gaussian term, we fix $\Lambda_t$ to the DHFS value of $0.157~\text{\AA}$ while retaining the best-fit values of $A_G$, $E_0$, and $\sigma$. The resulting QF is shown by the dashed blue curve in Fig.~\ref{fig:qf_gaussian}. For comparison, the dotted purple curve shows the corresponding BK+LDA prediction without the Gaussian contribution.

Although the Gaussian enhancement of electronic stopping is confined to a narrow energy interval around $E_0$, its effect on the QF extends to considerably higher recoil energies. This is a consequence of the collision cascade: a primary recoil with an initial energy well above $E_0$ can generate secondary recoils with energies near $E_0$, for which electronic stopping is enhanced. With $\Lambda_t$ fixed to the DHFS value, the modified model consequently overestimates many of the measured QFs at keV recoil energies. Reducing the value of $\Lambda_t$ lowers the baseline electronic stopping cross section, partially compensating for the additional ionization generated by the Gaussian term. This explains why the four-parameter fit favors a smaller screening length.

At a recoil energy of $254~{\rm eV}$, the unmodified BK+LDA model with $\Lambda_t=0.145~\text{\AA}$ inferred from CE$\nu$NS predicts a mean ionization energy of $39~{\rm eV}$, whereas the modified model at its best-fit point gives $60~{\rm eV}$. Using the revised $\gamma$-ray energy reported in Ref.~\cite{Kavner:2026ktt}, the ionization energies inferred from the neutron-capture measurements of Jones and Kraner, Collar et al., and Kavner and Jovanovic are $39.1\pm4.8~{\rm eV}$, $57.4\pm3.6~{\rm eV}$, and $62.2\pm5.7~{\rm eV}$, respectively. The modified model reproduces the latter two measurements within their uncertainties but still underestimates the QFs measured with iron-filtered neutrons in the recoil-energy range of $0.4$--$0.8~{\rm keV}$~\cite{Collar:2021fcl}. The microscopic origin of the phenomenological enhancement remains to be established.


\clearpage
\onecolumngrid

\begin{center}
    {\Large\bfseries Supplemental Material}
\end{center}

\setcounter{secnumdepth}{2}
\setcounter{section}{0}
\renewcommand{\thesection}{\Alph{section}}
\renewcommand{\thesubsection}{\thesection.\arabic{subsection}}

\setcounter{equation}{0}
\setcounter{figure}{0}
\setcounter{table}{0}

\renewcommand{\theequation}{S\arabic{equation}}
\renewcommand{\thefigure}{S\arabic{figure}}
\renewcommand{\thetable}{S\arabic{table}}

\section{Lindhard model}
\label{supp:lindhard}

In the Lindhard framework, a recoiling atom with kinetic energy $E_R$ transfers an energy $T_n$ to the target atom and energies $T_{ei}$ to individual electrons. After the collision, the scattered projectile, recoiling target atom, and secondary electrons have kinetic energies of $E_R-T_n-\sum_i T_{ei}$, $T_n-U$, and $T_{ei}-U_i$, respectively, where $U$ and $U_i$ are the corresponding atomic and electronic binding energies. Subsequent collisions of these particles give rise to a cascade through which the initial recoil energy is dissipated.
By summing the contributions from the individual branches of the collision cascade, Lindhard et al.~\cite{Lindhard:1963} obtained a general equation for an additive physical quantity,
\begin{equation}
    \int d\sigma_{n,e}\left[
    \bar{\varphi}\left(E_R-T_n-\sum_i T_{ei}\right)
    -\bar{\varphi}(E_R)
    +\bar{\varphi}(T_n-U)
    +\sum_i\bar{\varphi}_e(T_{ei}-U_i)
    \right]=0\,,
    \label{eq:supp_lindhard_general}
\end{equation}
where $\bar{\varphi}$ and $\bar{\varphi}_e$ denote the average values of the additive quantity associated with atoms and electrons, respectively, and $d\sigma_{n,e}$ is the differential cross section for the elementary collision.

For nuclear-recoil quenching, we identify $\bar{\varphi}$ with $\bar{\nu}$, the average energy ultimately transferred to atomic motion, such that the QF is given by $Q(E_R)=1-\bar{\nu}(E_R)/E_R$. Under the approximations introduced by Lindhard et al.~\cite{Lindhard:1963}, as detailed in Ref.~\cite{companion}, Eq.~\eqref{eq:supp_lindhard_general} reduces to
\begin{equation}
    S_e(E_R)\bar{\nu}'(E_R)
    =\int d\sigma_n\left[
    \bar{\nu}(E_R-T_n)
    -\bar{\nu}(E_R)
    +\bar{\nu}(T_n)
    \right]\,,
    \label{eq:supp_lindhard_equation}
\end{equation}
where $S_e(E_R)=\int d\sigma_e\sum_i T_{ei}$ is the electronic stopping cross section per target atom, $d\sigma_e$ and $d\sigma_n$ are the differential cross sections for electronic and nuclear collisions, respectively, and the prime denotes differentiation with respect to the energy argument. The calculation of $d\sigma_n$ and $S_e(E_R)$ is described in the following subsections.

\subsection{Nuclear stopping}
\label{supp:nuclear_stopping}

Nuclear stopping arises from the transfer of kinetic energy from the recoiling atom to surrounding atoms through elastic collisions. In the Lindhard framework~\cite{Lindhard:1963,lindhard1963b,Lindhard1968}, the interatomic interaction is approximated by a TF-screened Coulomb potential, with the screening length $a_{\rm TF}=0.8853a_0/(\sqrt{2}Z^{1/3})$ for identical atoms, where $a_0$ is the Bohr radius and $Z$ is the atomic number. The nuclear differential scattering cross section is given by~\cite{Lindhard1968,Winterbon1970}
\begin{equation}
    d\sigma_n=\pi a_{\rm TF}^2
    \frac{f(\sqrt{t})}{2t^{3/2}}dt\,,
    \label{eq:supp_nuclear_cross_section}
\end{equation}
where $f(\sqrt{t})$ is the dimensionless scattering function determined by the interatomic potential. For germanium self-recoils, the reduced recoil energy and energy-transfer variable are defined as $\epsilon=a_{\rm TF}E_R/(2Z^2e^2)$ and $t=\epsilon^2T_n/E_R$, respectively. The kinematically allowed range $0\leq T_n\leq E_R$ corresponds to $0\leq t\leq\epsilon^2$.

For the scattering function, we use the analytical parametrization given in Eq.~(3) of Ref.~\cite{Winterbon1970},
\begin{equation}
    f(\sqrt{t})=
    \frac{\lambda't^{1/6}}
    {\left[1+(2\lambda't^{2/3})^{2/3}\right]^{3/2}}\,,
    \label{eq:supp_nuclear_scattering_function}
\end{equation}
where $\lambda'=1.309$ was obtained by Winterbon et al.~\cite{Winterbon1970} through a least-squares fit to the numerical scattering function of Lindhard et al.~\cite{Lindhard1968}. This parametrization reduces to $f(\sqrt{t})\simeq\lambda't^{1/6}$ at small $t$ and recovers the Rutherford scattering limit $f(\sqrt{t})\simeq1/(2\sqrt{t})$ at large $t$.

The nuclear stopping cross section is defined as $S_n(E_R)=\int T_n\,d\sigma_n$. Substituting Eq.~\eqref{eq:supp_nuclear_cross_section} into this definition yields
\begin{equation}
    s_n(\epsilon)=\frac{1}{\epsilon}
    \int_0^\epsilon f(x)dx\,,
    \label{eq:supp_reduced_nuclear_stopping}
\end{equation}
where $x=\sqrt{t}$ and $s_n(\epsilon)=S_n(E_R)/(2\pi Z^2e^2a_{\rm TF})$ is the reduced nuclear stopping power. In the low-energy limit, this expression reduces to $s_n(\epsilon)\simeq(3\lambda'/4)\epsilon^{1/3}\simeq0.981\epsilon^{1/3}$~\cite{Winterbon1970}.

The reduced nuclear stopping power calculated from Eq.~\eqref{eq:supp_reduced_nuclear_stopping} agrees with the numerical values tabulated in Table 2b of Ref.~\cite{Lindhard1968} within $5\%$ for all tabulated points with $\epsilon\leq1$. The same nuclear scattering prescription is used throughout our analysis.

\subsection{Electronic stopping}
\label{supp:electronic_stopping_ls}

Within the LS theory, the electronic stopping cross section per target atom at low projectile velocities is given by~\cite{Lindhard1961,Lindhard:1963}
\begin{equation}
    S_e^{\rm LS}(E_R)=8\pi e^2a_0\xi_e
    \frac{Z_1Z_2}{(Z_1^{2/3}+Z_2^{2/3})^{3/2}}
    \frac{v}{v_0}\,,
    \label{eq:supp_ls_stopping}
\end{equation}
where $Z_1$ and $Z_2$ are the atomic numbers of the projectile and target atoms, respectively, $a_0$ is the Bohr radius, $v_0=e^2/\hbar$ is the Bohr velocity, and $\xi_e\simeq Z_1^{1/6}$ is an empirical correction factor~\cite{Lindhard1961,Sigmund:2019}. For the germanium self-recoils considered in this work, $Z_1=Z_2=Z$, and this expression gives $s_e^{\rm LS}(\epsilon)=k\sqrt{\epsilon}$ with $k\simeq0.157$. However, the complete derivation of the LS expression was not published~\cite{Moneta1997,sigmund2014,Sigmund2008}.

Electronic stopping can also be calculated from binary electron--ion scattering in a degenerate FEG~\cite{sigmund2014,PhysRevA.76.062902}. In the low-velocity limit ($v\ll v_F$), the electronic stopping cross section per target atom is given by $S_e=Zm_evv_F\sigma_{\rm tr}(v_F)$, where $v_F$ is the Fermi velocity and $\sigma_{\rm tr}(v_F)$ is the momentum-transfer cross section for electron--ion scattering, given in Eq.~(8.45) of Ref.~\cite{sigmund2014}. Using a Yukawa potential $V(r)=-Ze^2\exp(-r/a)/r$ to describe the electron--ion interaction in the first Born approximation (see Refs.~\cite{sigmund2014,companion} for details of the derivation), we obtain
\begin{equation}
    S_e^{\rm BS+FEG}(v,\varrho)
    =\frac{4Z^2m_e^2e^4v}{3\pi\hbar^3n_a}C_a(v_F)\,,
    \label{eq:supp_binary_result}
\end{equation}
where $n_a$ is the number density of target atoms, $\varrho=Zn_a$ is the electron number density, $v_F=\hbar\kappa_F/m_e$, and $\kappa_F=(3\pi^2\varrho)^{1/3}$. The dimensionless factor $C_a(v_F)$ is given by~\cite{sigmund2014}
\begin{equation}
    C_a(v_F)=\int_0^1 dz\,\frac{z^3}{(z^2+\zeta^2)^2}
    =\frac{1}{2}\left[\ln(1+\chi^2)-\frac{\chi^2}{1+\chi^2}\right]\,,
    \label{eq:supp_binary_stopping_factor}
\end{equation}
where $z=\kappa/(2\kappa_F)$, $\kappa$ is the momentum-transfer wave number, $\zeta^2=(\pi a_0\kappa_F)^{-1}$, and $\chi=2\kappa_Fa=1/\zeta$, with $a=\sqrt{\pi a_0/(4\kappa_F)}$ being the screening length of the Yukawa potential.

\section{Electronic stopping within dielectric response theory}
\label{supp:electronic_stopping}

We present the calculation of electronic stopping within dielectric response theory, starting from a bare nucleus moving through a homogeneous FEG and subsequently incorporating the electronic structures of the projectile and target atoms through the BK model and the LDA, respectively.

\subsection{Electronic stopping in a homogeneous free-electron gas}
\label{supp:feg}

Consider a bare nucleus moving through a homogeneous FEG. Within linear dielectric response theory, the response of the target electrons to the Coulomb field of the moving nucleus is characterized by the longitudinal dielectric function. The energy transferred to the electronic system is governed by the dissipative part of this response. For a bare nucleus of charge $Ze$ moving with velocity $v$ through a FEG of electron number density $\varrho$, the electronic stopping power is given by~\cite{Arista2014,LindhardWinther1964}
\begin{equation}
    -\left(\frac{dE}{dR}\right)_e
    =\frac{2Z^2e^2}{\pi v^2}
    \int_0^\infty\frac{d\kappa}{\kappa}
    \int_0^{\kappa v}d\omega\,\omega\,
    \operatorname{Im}\left[-\frac{1}{\varepsilon(\kappa,\omega)}\right]\,,
    \label{eq:supp_dielectric_stopping}
\end{equation}
Within the random-phase approximation at zero temperature, the Lindhard dielectric function is given by $\varepsilon(z,u)=1+(\zeta^2/z^2)[f_1(z,u)+if_2(z,u)]$~\cite{LindhardWinther1964,Arista2014}, where $u=\omega/(\kappa v_F)$.

In the low-velocity limit ($v\ll v_F$), we retain the static response $f_1(z,0)=1/2+[(1-z^2)/(4z)]\ln|(1+z)/(1-z)|$ and take $f_2(z,u)\simeq\pi u/2$ for $0<z<1$, with vanishing contributions from $z>1$ at leading order. Transforming the integration variables to $(z,u)$ in Eq.~\eqref{eq:supp_dielectric_stopping}, performing the integration over $u$, and dividing by the target-atom number density $n_a$, we obtain the electronic stopping cross section per target atom,
\begin{equation}
    S_e^{\rm BN+FEG}(v,\varrho)
    =\frac{4Z^2m_e^2e^4v}{3\pi\hbar^3n_a}
    \int_0^1 dz\,
    \frac{z^3}{[z^2+\zeta^2f_1(z,0)]^2}\,,
    \label{eq:supp_bare_nucleus_stopping}
\end{equation}
Under the additional approximation $f_1(z,0)\simeq1$, the integral in Eq.~\eqref{eq:supp_bare_nucleus_stopping} reduces to the dimensionless factor $C_a(v_F)$ given in Eq.~\eqref{eq:supp_binary_stopping_factor}. The BN+FEG result thus reduces to the BS+FEG expression in Eq.~\eqref{eq:supp_binary_result}. Further details of the derivation are provided in Ref.~\cite{companion}.

As shown in Fig.~\ref{fig:Se} of the main text, both the BN+FEG and LS results exhibit a linear velocity dependence, $S_e\propto v$, corresponding to $s_e\propto\sqrt{\epsilon}$ in the low-energy limit. However, their proportionality coefficients differ substantially. For germanium self-recoils in a homogeneous FEG with $\varrho=Zn_a$, the electronic stopping cross section predicted by Eq.~\eqref{eq:supp_bare_nucleus_stopping} is approximately 77 times that given by Eq.~\eqref{eq:supp_ls_stopping}. In the following subsections, we incorporate the screening of the projectile nuclear charge by its bound electrons through the BK model and account for the spatial inhomogeneity of the target electron density through the LDA.

\subsection{Brandt--Kitagawa effective-charge correction}
\label{supp:bk}

To account for the screening of the projectile nuclear charge by its bound electrons, we use the BK model~\cite{Brandt1982}, in which the bare nuclear charge $Ze$ is replaced by a momentum-dependent effective charge $ZeF(\kappa)$. Incorporating this effective-charge correction into Eq.~\eqref{eq:supp_bare_nucleus_stopping}, we obtain the electronic stopping cross section per target atom,
\begin{equation}
    S_e^{\rm BK+FEG}(v,\varrho)
    =\frac{4Z^2m_e^2e^4v}{3\pi\hbar^3n_a}
    \int_0^1 dz\,
    \frac{z^3F^2(2z\kappa_F)}
    {[z^2+\zeta^2f_1(z,0)]^2}\,,
    \label{eq:supp_bk_feg_stopping}
\end{equation}
where $F(\kappa)$ is the Fourier transform of the total projectile charge distribution normalized to the bare nuclear charge,
\begin{equation}
    F(\kappa)=1-\frac{\widetilde{\varrho}_p(\kappa)}{Z}
    =\frac{f_{\rm ion}+\kappa^2\Lambda_p^2}
    {1+\kappa^2\Lambda_p^2}\,,
    \label{eq:supp_bk_screening_factor}
\end{equation}
with $\widetilde{\varrho}_p(\kappa)$ being the Fourier transform of the projectile bound-electron density. The effective charge approaches the net ionic charge $Zef_{\rm ion}$ and the bare nuclear charge $Ze$ in the limits $\kappa\to0$ and $\kappa\to\infty$, respectively.

Within the BK model, the projectile bound-electron density is given by~\cite{Brandt1982}
\begin{equation}
    \varrho_p(r)=\frac{Z(1-f_{\rm ion})}{4\pi\Lambda_p^2r}
    \exp\left(-\frac{r}{\Lambda_p}\right)\,,
    \label{eq:supp_bk_projectile_density}
\end{equation}
where $f_{\rm ion}=(Z-N_b)/Z$ is the ionization fraction and $N_b$ is the number of bound electrons. The projectile screening length $\Lambda_p$ is determined by minimizing the statistical energy of the bound electrons at fixed $N_b$~\cite{Brandt1982,MatharPosselt1995},
\begin{equation}
    \Lambda_p=\frac{0.48(1-f_{\rm ion})^{2/3}}
    {Z^{1/3}[1-(1-f_{\rm ion})/7]}a_0\,.
    \label{eq:supp_bk_projectile_length}
\end{equation}

An early description of the projectile ionization fraction was based on Bohr's stripping criterion, according to which electrons with orbital velocities smaller than the projectile velocity are assumed to be stripped. Within the TF model, the characteristic electronic velocity scales as $Z^{2/3}v_0$, leading to $f_{\rm ion}\sim v/(Z^{2/3}v_0)$ at low degrees of ionization~\cite{Ziegler1988,sigmund2014}. Based on the scaling of measured heavy-ion stopping powers relative to those of protons at the same velocity in the same target material, the Northcliffe relation provides an empirical parametrization of the charge fraction~\cite{Ziegler1988},
\begin{equation}
    f_{\rm ion}=1-A\exp\left(B\frac{v}{Z^{2/3}v_0}\right)\,,
    \label{eq:supp_northcliffe}
\end{equation}
where $A$ and $B$ are empirical fitting parameters. In this work, we adopt the commonly used choice $A=1$ and $B=-1$~\cite{sigmund2014}, which reproduces the linear velocity dependence of the Bohr relation in the low-velocity limit and approaches full ionization at high velocities. Further details of the BK model are provided in Ref.~\cite{companion}.

\subsection{Local-density approximation for target electrons}
\label{supp:lda}

In the BK+FEG calculation, the electronic structure of the projectile is taken into account, while the target electrons are still described by a homogeneous FEG. To account for the spatial inhomogeneity of the target electrons, we use the LDA. Following Eq.~(8.64) in Ref.~\cite{sigmund2014}, the electronic stopping cross section per target atom is given by
\begin{equation}
    S_e^{\rm BK+LDA}(E_R)=\int_0^\infty 4\pi r^2dr\,\varrho_t(r)\widehat{S}_e(v,\varrho_t(r))\,,
    \label{eq:supp_bk_lda_stopping}
\end{equation}
where $\widehat{S}_e(v,\varrho_t(r))$ is the electronic stopping cross section per target electron obtained from the BK-corrected dielectric-response calculation at the local electron density $\varrho_t(r)$. Within the LDA, the uniform electron density $\varrho$ is replaced by the radial density distribution $\varrho_t(r)$. Consequently, the Fermi wave number and the density-dependent screening parameter become local quantities, $\kappa_F(r)=[3\pi^2\varrho_t(r)]^{1/3}$ and $\zeta^2(r)=[\pi a_0\kappa_F(r)]^{-1}$, respectively. The local electron density thus enters both the dielectric response of the target electrons and the momentum argument of the effective-charge factor $F(2z\kappa_F(r))$, while the projectile quantities $f_{\rm ion}$ and $\Lambda_p$ remain fixed at a given recoil energy.

For the electron density distribution of the neutral target atom, we use the functional form of the BK electron density~\cite{Brandt1982},
\begin{equation}
    \varrho_t(r;\Lambda_t)=\frac{Z}{4\pi\Lambda_t^2r}\exp\left(-\frac{r}{\Lambda_t}\right)\,,
    \label{eq:supp_target_electron_density}
\end{equation}
which satisfies the normalization condition $\int d^3r\,\varrho_t(r;\Lambda_t)=Z$. We determine $\Lambda_p$ at each recoil energy from Eq.~\eqref{eq:supp_bk_projectile_length} and fit a single target screening length $\Lambda_t$ to the CE$\nu$NS spectra.
Expressing Eq.~\eqref{eq:supp_bk_feg_stopping} in terms of the electronic stopping cross section per target electron and evaluating it at the local electron density, we obtain from Eq.~\eqref{eq:supp_bk_lda_stopping}
\begin{equation}
    S_e^{\rm BK+LDA}(E_R;\Lambda_t)=
    \frac{16Z^2m_e^2e^4v}{3\hbar^3}
    \int_0^\infty r^2dr\int_0^1dz\,
    \frac{z^3F^2(2z\kappa_F(r))}
    {[z^2+\zeta^2(r)f_1(z,0)]^2}\,,
    \label{eq:supp_final_electronic_stopping}
\end{equation}
where the dependence on $\Lambda_t$ enters through the local quantities $\kappa_F(r)$ and $\zeta^2(r)$.

The physical meaning of $\Lambda_t$ can be understood in terms of the atomic screening function $\phi_t(r)$, which is related to the electrostatic potential energy of an electron through $V_t(r)=-Ze^2\phi_t(r)/r$. For a spherically symmetric electron distribution, Poisson's equation gives $d^2\phi_t(r)/dr^2=4\pi r\varrho_t(r;\Lambda_t)/Z$ for $r>0$~\cite{Salvat:1987zz}. Substituting Eq.~\eqref{eq:supp_target_electron_density} and imposing the boundary conditions $\phi_t(0)=1$ and $\phi_t(\infty)=0$, we obtain
\begin{equation}
    \phi_t(r)=\exp\left(-\frac{r}{\Lambda_t}\right)\,.
    \label{eq:supp_target_screening_function}
\end{equation}
Since $\phi_t(\Lambda_t)=1/e$, the parameter $\Lambda_t$ corresponds to the radial distance at which the magnitude of the screened Coulomb potential is reduced to $1/e$ of its unscreened value at the same distance. Within the assumed electron-density profile, a larger $\Lambda_t$ corresponds to a more spatially extended electron distribution and a slower radial decay of the screening function.

Using the electronic stopping cross section per target atom in Eq.~\eqref{eq:supp_final_electronic_stopping} together with the nuclear scattering cross section described in Section A.1, we numerically solve the Lindhard equation to obtain the QF for different values of $\Lambda_t$. Further details of the calculation are provided in Ref.~\cite{companion}.

\section{CE$\nu$NS event spectra and statistical analysis}
\label{supp:experimental_analysis}

To constrain the characteristic atomic screening length $\Lambda_t$, we analyze the CE$\nu$NS measurements from COHERENT Ge-Mini~\cite{COHERENT:2026yje} and CONUS+ runs 1 and 2~\cite{Ackermann:2025obx,Ackermann:2026bup}. The expected nuclear-recoil spectrum is calculated by integrating the SM CE$\nu$NS differential cross section over the incident neutrino spectrum,
\begin{equation}
    \frac{dR_{\rm CE\nu NS}}{dE_R}=N_T\sum_\ell\int_{E_\nu^{\rm min}}^{E_\nu^{\rm max}}dE_\nu\,\frac{d\Phi_\ell}{dE_\nu}\frac{d\sigma_\ell}{dE_R}\,,
    \label{eq:supp_recoil_spectrum}
\end{equation}
where $N_T$ is the number of target nuclei, $d\Phi_\ell/dE_\nu$ is the differential neutrino fluence of flavor $\ell$ integrated over the data-taking period, and $d\sigma_\ell/dE_R$ is the corresponding differential cross section. The minimum neutrino energy required to produce a nuclear recoil of energy $E_R$ is $E_\nu^{\rm min}=(E_R+\sqrt{E_R^2+2m_NE_R})/2$, where $m_N$ is the nuclear mass, and $E_\nu^{\rm max}$ is the upper endpoint of the incident neutrino spectrum. Details of the CE$\nu$NS cross section and the neutrino spectra are provided in Ref.~\cite{companion}.

The nuclear-recoil energy is related to the ionization energy through $E_{\rm ee}=Q(E_R)E_R$. For a strictly increasing relation between $E_{\rm ee}$ and $E_R$, the corresponding ionization-energy spectrum is obtained as
\begin{equation}
    \frac{dR_{\rm CE\nu NS}}{dE_{\rm ee}}=\frac{dR_{\rm CE\nu NS}}{dE_R}\left[Q(E_R)+E_R\frac{dQ(E_R)}{dE_R}\right]^{-1}\,,
    \label{eq:supp_ionization_spectrum}
\end{equation}
where the quantities on the right-hand side are evaluated at the recoil energy corresponding to $E_{\rm ee}$. Taking into account the detector response and detection efficiency, the expected number of CE$\nu$NS events in the $i$-th reconstructed-energy bin is given by
\begin{equation}
    R_i^{\rm CE\nu NS}=\int_{E_{\rm reco}^{i}}^{E_{\rm reco}^{i+1}}dE_{\rm reco}\,\epsilon_{\rm det}(E_{\rm reco})\int_0^\infty dE_{\rm ee}\,G(E_{\rm reco},E_{\rm ee})\frac{dR_{\rm CE\nu NS}}{dE_{\rm ee}}\,,
    \label{eq:supp_binned_events}
\end{equation}
where $\epsilon_{\rm det}$ is the detection efficiency and $G(E_{\rm reco},E_{\rm ee})$ is the detector energy-response function.

\begin{figure}[t]
    \centering
    \includegraphics[width=0.55\textwidth]{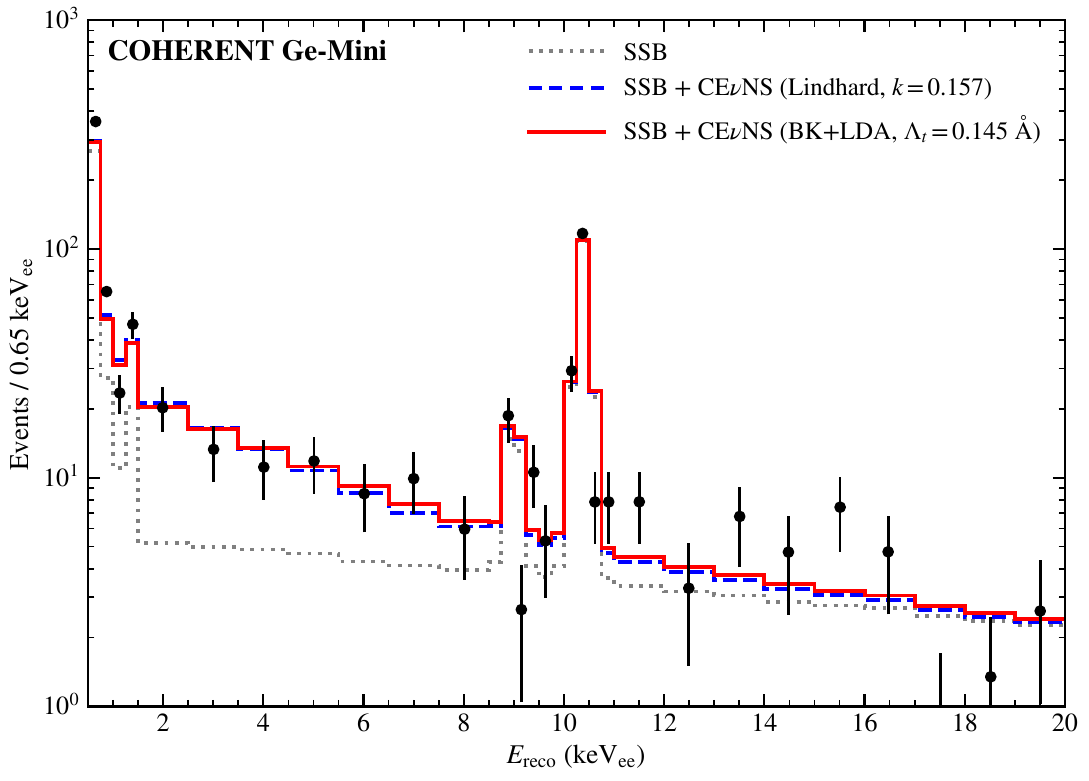}
    \caption{Reconstructed ionization-energy spectrum measured by COHERENT Ge-Mini~\cite{COHERENT:2026yje}. The gray curve represents the steady-state background (SSB), while the blue and red curves show the signal-plus-background predictions obtained using the Lindhard QF with $k=0.157$ and the BK+LDA QF with the combined best-fit screening length $\Lambda_t=0.145~\text{\AA}$, respectively.}
    \label{fig:supp_coherent_spectrum}
\end{figure}
\begin{figure}[t]
    \centering
    \includegraphics[width=0.48\textwidth]{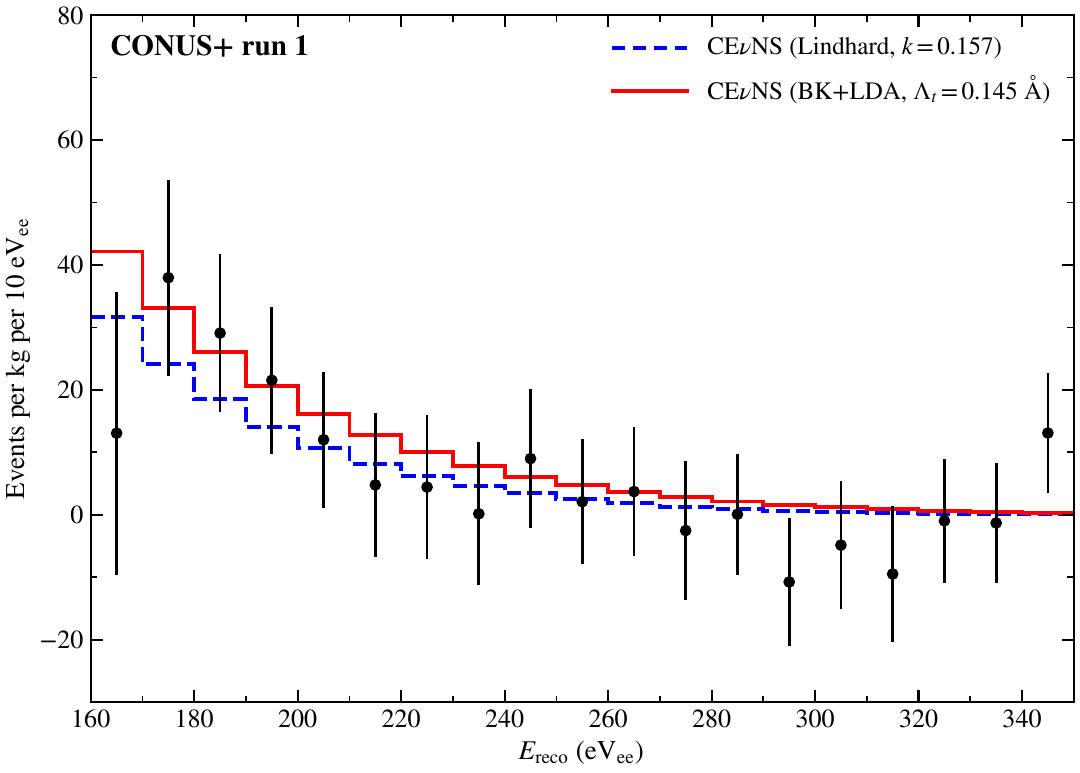}
    \hfill
    \includegraphics[width=0.48\textwidth]{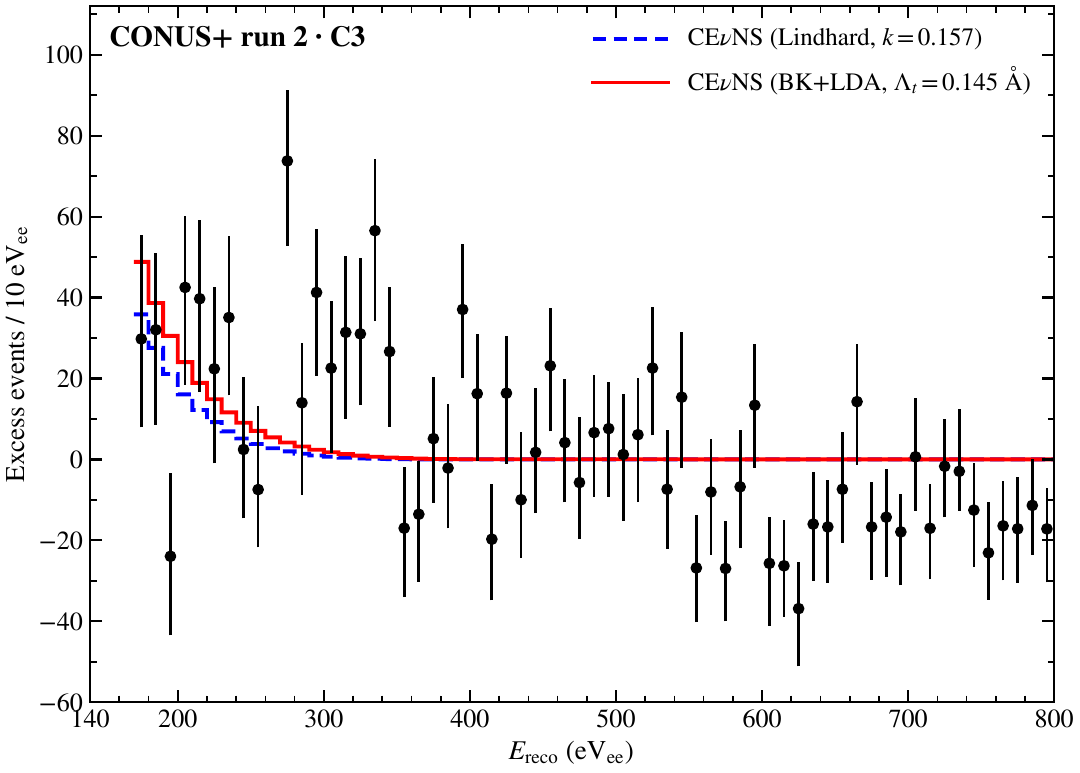}


    \includegraphics[width=0.48\textwidth]{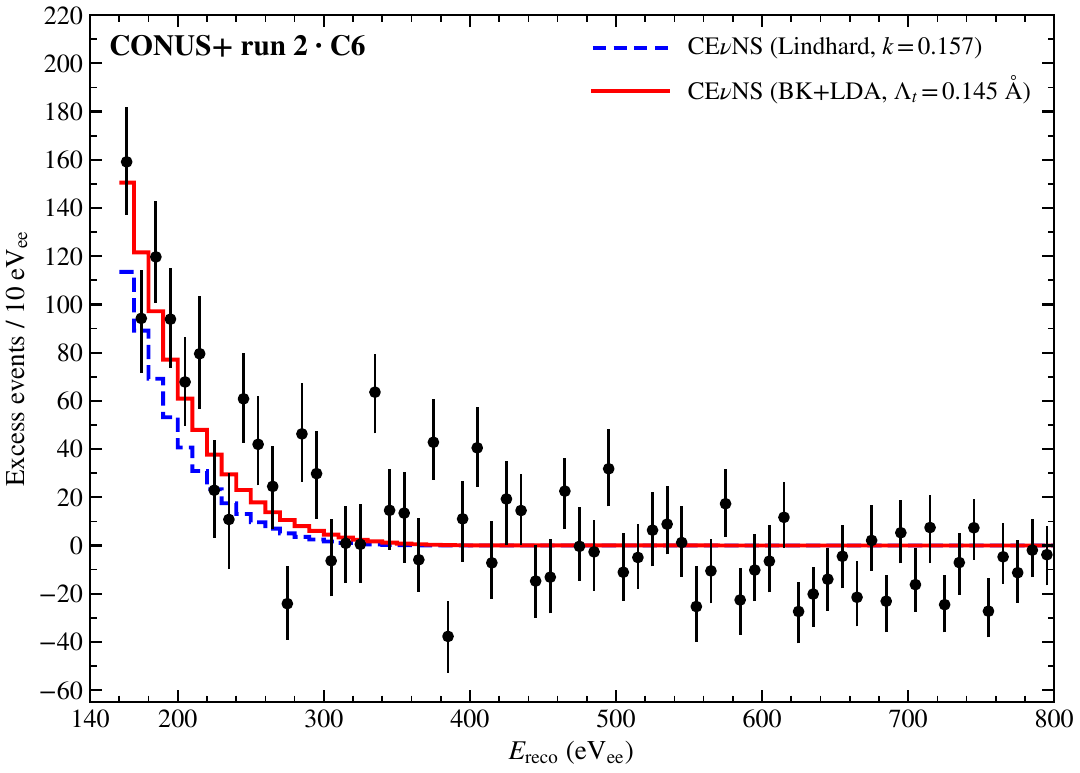}
    \hfill
    \includegraphics[width=0.48\textwidth]{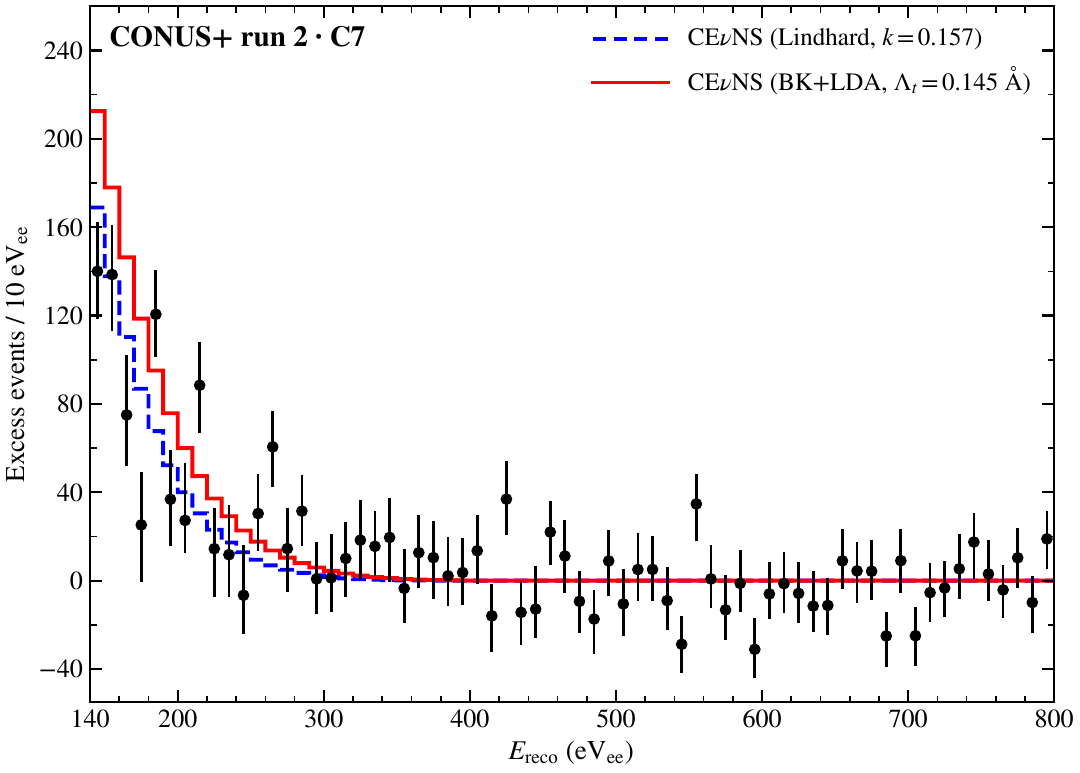}
    \caption{Background-subtracted ionization-energy spectra from CONUS+ run 1 (upper left) and the C3 (upper right), C6 (lower left), and C7 (lower right) detectors of run 2~\cite{Ackermann:2025obx,Ackermann:2026bup}. The blue and red curves represent the SM CE$\nu$NS predictions obtained using the Lindhard QF with $k=0.157$ and the BK+LDA QF with the combined best-fit screening length $\Lambda_t=0.145~\text{\AA}$, respectively. The background-subtracted spectra of run 2 are shown for illustration, while the statistical analysis uses the reactor-on event counts.}
    \label{fig:supp_conus_spectrum}
\end{figure}

Figures~\ref{fig:supp_coherent_spectrum} and \ref{fig:supp_conus_spectrum} compare the measured ionization-energy spectra with the Lindhard and BK+LDA predictions. For BK+LDA, we use the combined best-fit value of $\Lambda_t$ given in Eq.~\eqref{eq:lambda_combined}. The differences between the predicted spectra reflect the different descriptions of nuclear-recoil quenching.
For each value of $\Lambda_t$, we calculate the corresponding QF and expected event spectra. We perform individual and combined analyses of the three data sets, treating their normalization nuisance parameters independently. The combined constraint is obtained by summing the individual $\chi^2$ contributions at a common value of $\Lambda_t$. The resulting constraints are presented in Fig.~\ref{fig:lambdat_1d} of the main text. Details of the experimental inputs and statistical treatment are provided in Ref.~\cite{companion}.

\end{document}